%% file: main.tex
\documentclass[11pt]{article}
\usepackage[margin=1in]{geometry}
\usepackage{amsthm,amsfonts,amsmath,amssymb}
\usepackage{mathtools}
\usepackage{enumerate,graphicx}
\usepackage{xspace}
\usepackage{boxedminipage}
\usepackage{url}
\usepackage{accents}
\usepackage{multirow}
\usepackage{booktabs}
\usepackage{subcaption}
\usepackage{enumitem}
\usepackage{fullpage}
\usepackage{tikz}
\usepackage{natbib}
\usepackage{tikz-cd}
\usepackage{thmtools}
\usepackage{thm-restate}
\usepackage{array}
\usepackage{booktabs}
\usepackage{threeparttable}
\usepackage{tcolorbox}
\usepackage{ulem}
\usepackage{subcaption}
\usepackage{needspace}

\usepackage[bookmarks=false,
breaklinks=false,pdfborder={0 0 1},colorlinks=true,allcolors=blue, hypertexnames=false]{hyperref}
\usepackage[capitalise]{cleveref}

\DeclareMathOperator*{\argmin}{arg\,min}

\DeclareRobustCommand{\kC}{k\mathrm{C}}
\DeclareRobustCommand{\FL}{\mathrm{FL}}

\usepackage{algorithm}
\usepackage{algpseudocode}

\usepackage{color-edits}[showdeletions]

\def\opt{\mathrm{OPT}}

\def\R{R}
\DeclareRobustCommand{\SoR}{\mathrm{sum}\text{-}\mathrm{of}\text{-}\mathrm{radii}}
\DeclareRobustCommand{\PoR}{\SoR^p}

\DeclareRobustCommand{\SoRbrief}{\mathrm{SoR}}
\DeclareRobustCommand{\PoRbrief}{\SoRbrief^p}

\DeclareRobustCommand{\kcenter}{k\text{-}\mathrm{center}}

\newtheorem*{theorem*}{Theorem}

\newtheorem{lemma}{Lemma}[section]
\newtheorem{theorem}[lemma]{Theorem}

\newtheorem{claim}[lemma]{Claim}

\theoremstyle{definition}

\newtheorem{definition}[lemma]{Definition}

\newcommand{\eps}{\varepsilon}

\title{Scalable Algorithms for Sum-of-Radii Clustering with Bounded Radii}
\author{
  Mehrshad Taziki\thanks{\texttt{mtaziki@ethz.ch}}\\
  {\normalsize ETH Z\"urich}
  \and
  Ali Vakilian\thanks{\texttt{a.vakilian@rutgers.edu}}\\
  {\normalsize Rutgers University}
}
\date{}

\begin{document}
\maketitle
\begin{abstract}
    The sum-of-radii (SoR) clustering is a well-studied clustering method with applications in resource allocation and data summarization, where the goal is to minimize the total radii of clusters. However, this objective often leads to excessively large clusters, which is undesirable in many practical settings. We formalize this limitation by proving tight bicriteria lower bounds on the simultaneous approximability of the SoR and $k$-center objectives. This motivates the \emph{bounded-radius sum-of-radii clustering problem} (BRSoR), which is to minimize the total cluster radii while ensuring no cluster exceeds a specified maximum radius. We present a scalable greedy algorithm that achieves an $O(\log n)$-approximation. By initializing the algorithm with a carefully constructed clustering, we improve the approximation ratio to $O(\log k)$. Empirical evaluations demonstrate that the greedy algorithm is both scalable and effective on large datasets, outperforming the LP-based method in runtime while achieving comparable solution quality. Furthermore, we extend our results to generalizations such as the bounded-radius sum-of-$\mathrm{radii}^p$ ($\text{BRSoR}^p$) objective, for which we provide efficient algorithms with strong theoretical guarantees.
   
\end{abstract}

    

\input{Sections/Intro}

\input{Sections/Hardness}

\input{Sections/Logarithmic-Approx}

\input{Sections/Experiments}



\section*{Acknowledgment}
The authors are grateful to Chandra Chekuri for his contributions during the early stages of this project. A.V. was supported in part by NSF CAREER Award CAIF-2638918. 


\bibliographystyle{abbrvnat}
\bibliography{references}

\newpage

\appendix

\input{Sections/Appendix/MoreExperiments}

\input{Sections/Appendix/TightEuclidean}

\input{Sections/Appendix/prooflogk}

\input{Sections/Appendix/HigherNormSoR}

\input{Sections/Appendix/LPbased}

\end{document}

%% file: Sections/Intro.tex
\section{Introduction}
Clustering asks us to cover a set of points with a few balls, and the objective we choose reflects what we want from the cover.
Minimizing the sum of the balls' radii rewards overall compactness, but it tolerates one cluster that grows very large; minimizing the largest radius (the $k$-center objective) rules that out, but is indifferent to how the remaining clusters grow.
This motivates the problem we study here, the \emph{bounded-radius sum-of-radii} problem, which sits between the two: minimize the sum of radii subject to a hard cap $R$ on every radius.

Formally, let $(P,d)$ be a metric space with $|P|=n$, and let $k$ be the target number of clusters.
A solution chooses a set of centers $C\subseteq P$ with $|C|\le k$ and radii $r:C\to\mathbb{R}_{\ge 0}$ whose balls cover $P$, that is, every $p\in P$ satisfies $d(p,c)\le r(c)$ for some $c\in C$.
The \emph{sum-of-radii} (SoR) objective is $\sum_{c\in C} r(c)$, and the \emph{$k$-center} objective is $\max_{c\in C} r(c)$.
The \emph{bounded-radius sum-of-radii} (BRSoR) problem asks for the cover of minimum SoR cost among those in which $r(c)\le R$ for every $c\in C$, so that a single bound $R$ controls the worst-case radius while the sum is minimized.
\begin{figure}[t]
  \centering
  \includegraphics[width=0.48\columnwidth]{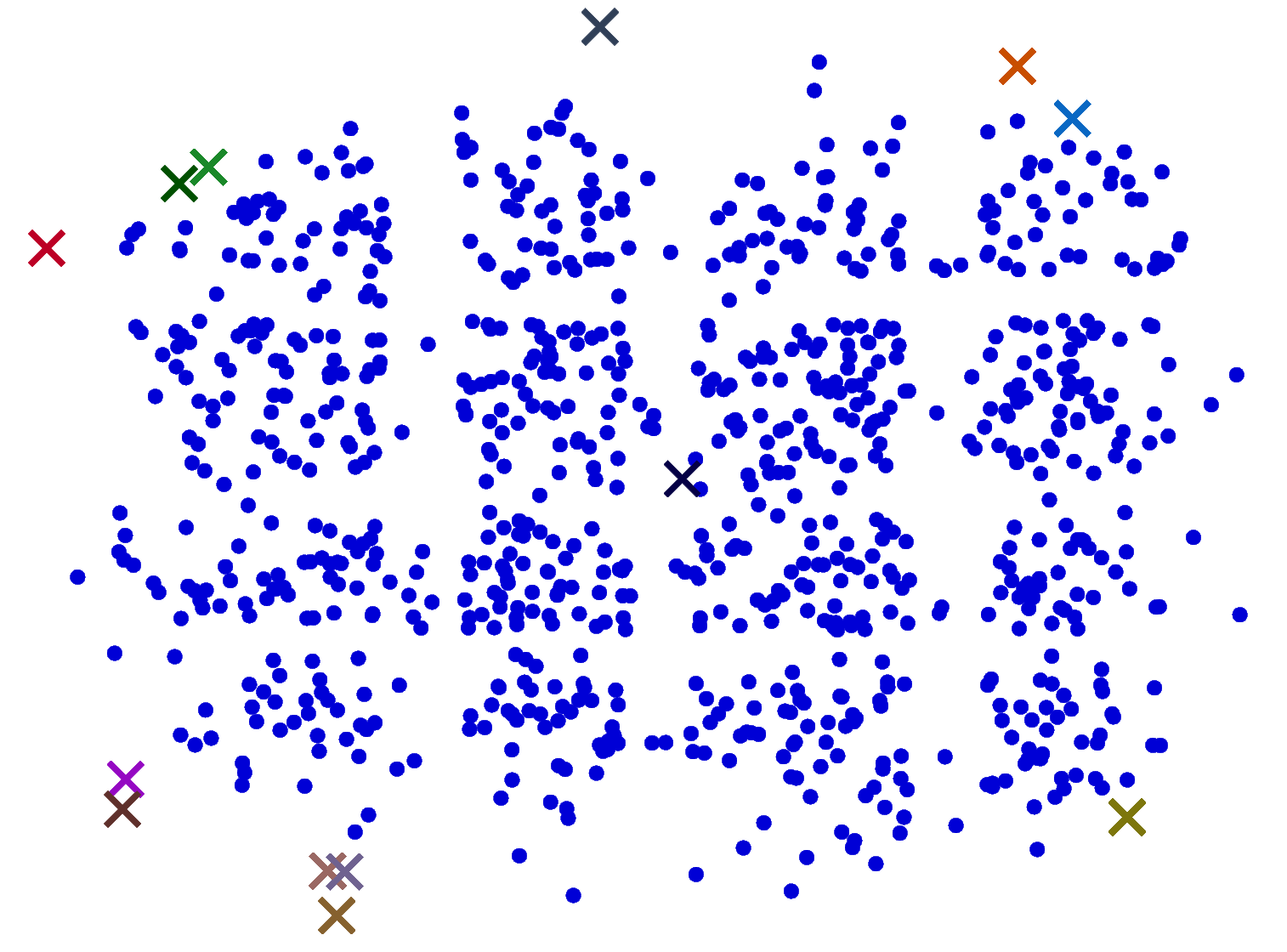}\hfill
  \includegraphics[width=0.48\columnwidth]{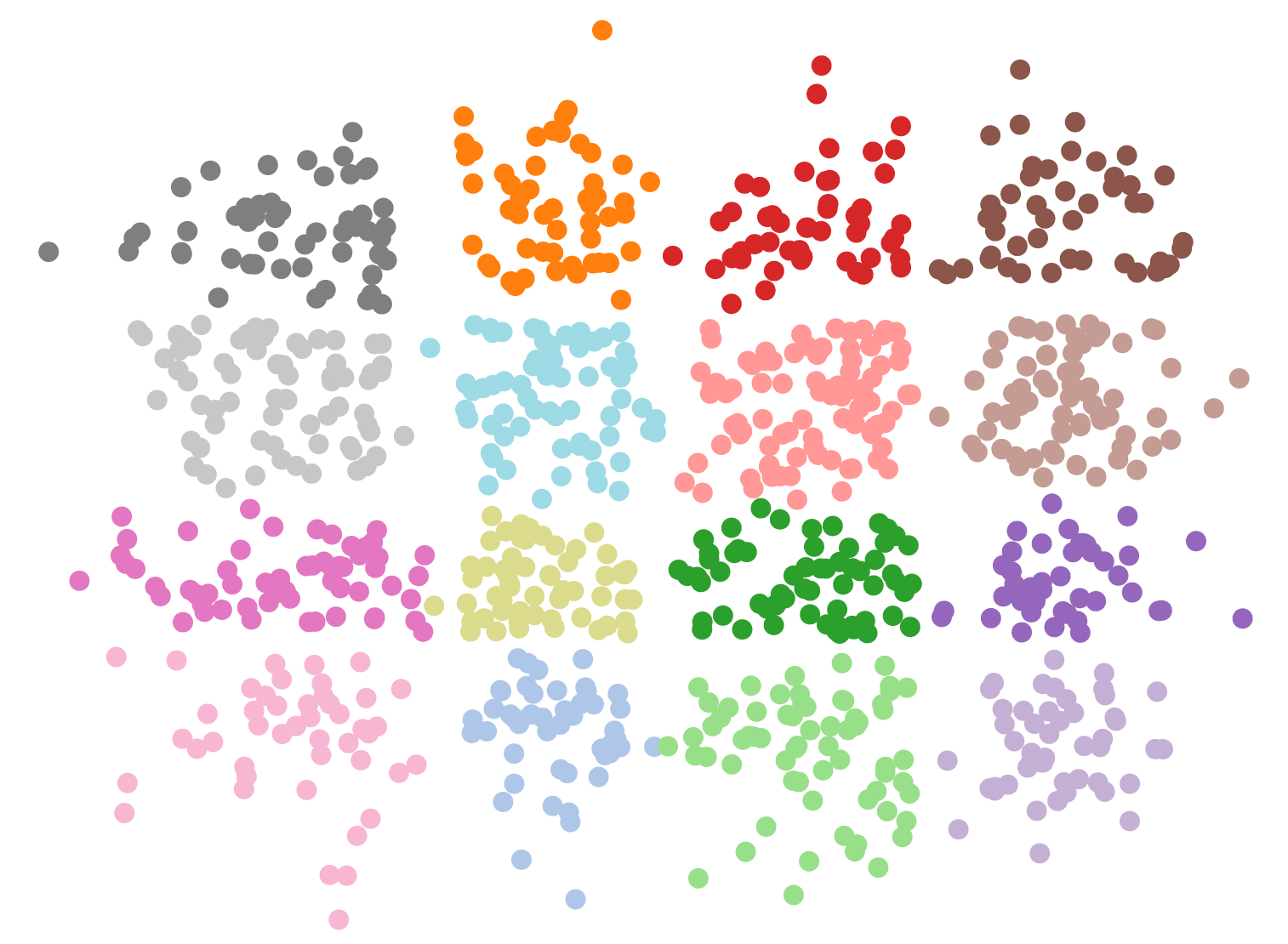}\\
  \makebox[0.48\columnwidth]{(a)}\hfill
  \makebox[0.48\columnwidth]{(b)}
  \caption{The instance consists of a 2-dimensional Euclidean
  dataset with 958 points and $k = 16$. The sum-of-radii
  clustering, shown in (a), tends to form one large cluster and
  $k-1$ clusters with zero radii, which is undesirable in
  many applications. In contrast, (b) illustrates a more
  ``natural'' and desirable clustering of the instance.}
  \label{fig:bad-instance}
\end{figure}

Intuitively, in $\mathbb{R}^d$ (and more generally in doubling metrics), a ball
of radius $\alpha r$ can cover the points of up to $\alpha^{O(d)}$ disjoint
balls of radius $r$. Enlarging one cluster's radius by a constant factor can
therefore render many smaller clusters redundant, so the sum-of-radii objective
favors solutions that allocate most of the radius budget into a single large
cluster while the remaining $k-1$ clusters cover only small residual regions.
This effect explains the behavior in Figure~\ref{fig:bad-instance}.


The BRSoR formulation naturally interpolates between the SoR and $k$-center objectives:
the sum $\sum_{c\in C} r(c)$ captures global efficiency, while the bound $R$ prevents any single cluster from becoming excessively large.
Equivalently, BRSoR can be viewed as minimizing SoR \emph{under a worst-case service guarantee}, making it well-suited to applications where one must control both overall cost and the maximum distance to a representative.
Examples include facility placement and public service planning (where $R$ represents a service-level requirement), as well as wireless and distributed systems (where $R$ corresponds to range, latency, or reliability constraints).


Beyond \emph{which} clustering to compute, a central concern at modern data
scales is \emph{how fast} one can compute it. Here sum-of-radii is at a marked
disadvantage relative to other clustering objectives. The $k$-center objective admits the $O(nk)$-time Gonzalez algorithm \citep{gonzalez1985clustering}, and near-linear-time coreset and sampling
methods are known for $k$-median and $k$-means; by contrast, every known
constant- or near-constant-factor approximation for sum-of-radii is built on
LP-rounding or primal-dual frameworks that enumerate the $\Theta(n^2)$
candidate balls $\{B(i,d(i,j))\}$ and optimize over them. This costs at least
quadratic time, and considerably more in the strongest cases; e.g., the state-of-the-art
$(3+\eps)$-approximation of~\citet{buchem2024} shows a running time of $O\left(n^{7+O(1/\eps)}\right)$. Such running times are prohibitive on the inputs where clustering is now
routinely deployed. 

\subsection{Our Results and Techniques}
We begin by investigating the extent to which the $k$-center and sum-of-radii objectives can be approximated simultaneously. In particular, we prove that these two objectives are inherently incompatible. 

\Needspace{5\baselineskip}

\begin{restatable}{theorem}{thmconflict}
\label{thm:conflicting-objectives}
\label{thm:conflict}
For any $\alpha = O(k)$, an $\alpha$-approximation for the $k$-center objective incurs an $\Omega(k/\alpha)$ approximation ratio for the SoR objective in the worst case. This incompatibility persists even if the algorithm is allowed to select $O(k)$ centers.
\end{restatable}

The preceding construction admits a high-dimensional Euclidean embedding and, by the JL lemma~\citep{johnson1984extensions}, an embedding into $\mathbb{R}^{O(\log n)}$ with constant distortion. Thus, the same lower bound holds for $d=\Omega(\log n)$. Next, we show that a similar incompatibility phenomenon holds even in low-dimensional Euclidean metrics. 

\begin{restatable}{theorem}{thmconflicteuclidean}
\label{thm:conflicting-objectives-euclidean}
\label{thm:conflict-euclidean}
Fix any constant $d\ge 2$.
For instances in $\mathbb{R}^d$, any $O(1)$-approximation algorithm for the $k$-center objective cannot guarantee better than an $\Omega(k^{1-1/d})$-approximation for the SoR objective. This incompatibility persists even if the algorithm is allowed to select $O(k)$ centers.
\end{restatable}
Moreover, the above trade-offs are tight; there exist algorithms that match these bounds of Theorem~\ref{thm:conflicting-objectives} and~\ref{thm:conflicting-objectives-euclidean}. A detailed description of these algorithms and their guarantees can be found in Appendix~\ref{app:tightness-both}.

\medskip
Motivated by this negative result, we turn to the {\em bounded-radius sum-of-radii} problem and develop algorithms that offer explicit trade-offs between approximation guarantees and running time. We give the first $\widetilde{O}(nk + k^3)$ time approximation algorithms for
sum-of-radii clustering, in the bounded-radius setting motivated above (and, since BRSoR with $R=\infty$ is exactly SoR, for SoR itself). 

\begin{enumerate}[leftmargin=*]
    \item Our first algorithm runs in time $\widetilde{O}(nk + k^3)$ and returns an $O(\frac{\log n}{\eps})$-approximation for BRSoR. 
    The algorithm is bicriteria, in that it may violate the radius bound by a factor of at most $2+\eps$ (i.e., it uses radii at most $(2+\eps)R$); see Theorem~\ref{thm:greedy-linear}.

    \item Our second algorithm achieves a stronger $O(\log k)$-approximation for BRSoR, at the cost of a higher running time of $O(n^2 \log k + nk^2)$. 
    This algorithm is also bicriteria and violates the radius bound by at most a factor of $5$ (i.e., it uses radii at most $5R$); see Theorem~\ref{thm:greedy-improved-approx}.
\end{enumerate}

In particular, when $k = \tilde O(1)$, a common scenario in practice, our first algorithm runs in time $\widetilde{O}(n)$, which is near linear. Moreover, for $k = \tilde O(\sqrt{n})$, our first algorithm matches the runtime of the classic Greedy algorithm of \citet{gonzalez1985clustering} up to polylogarithmic factors.
Since BRSoR generalizes the classical SoR objective, our guarantees immediately holds for SoR as well. 
In contrast, the best known polynomial-time constant-factor approximations for SoR in general metrics (e.g.,~\citet{friggstad2022improved,buchem2024}) are based on LP-based approaches and operate over the $O(n^2)$ candidate balls of the form $B(i,d(i,j))$, which requires at least quadratic time in general\footnote{In fact, the actual runtime could be much higher; e.g.,~\cite{buchem2024} analysis shows $O\left(n^{7+O(\frac{1}{\eps})}\right)$.}.

Formally, we present the following results. Let $\opt^R_{\SoRbrief}$ denote the optimal value of the bounded-radius sum-of-radii clustering for a given instance with a radius bound $R$.

\begin{restatable}{theorem}{thmgreedytightviol}
 \label{thm:warmup}
 \label{thm:greedy-log}
Given an upper bound $R$ on the maximum cluster radius and a parameter $0 < \eps \leq 1$, there exists an algorithm that runs in time $O(n^3)$ and outputs a clustering $\mathcal{C}=\{C_1, \cdots, C_k\}$ with respective radii $\{r_1, \cdots, r_k\}$, such that $\sum_{i=1}^k r_i \le O\left(\frac{1}{\eps} \log n\right) \cdot \opt^R_{\SoRbrief}$, and $\max_{i \in [k]} r_i \le (2+\eps)R$. We denote this algorithm by $\textbf{D-Greedy}$.
\end{restatable}

\begin{restatable}{theorem}{thmlinear}
\label{thm:greedy-linear}
   Given an upper bound $R$ on the maximum cluster radius and a parameter $0 < \eps \leq 1$, there exists a randomized algorithm that, with high probability, runs in time $O(nk \log^3 n + k^3)$ and outputs a clustering $\mathcal{C}=\{C_1, \cdots, C_k\}$ with respective radii $\{r_1, \cdots, r_k\}$, such that $\sum_{i=1}^k r_i \le O(\frac{\log n}{\eps}) \cdot \opt^R_{\SoRbrief}$, and $\max_{i \in [k]} r_i \le (2+\eps)R$. We denote this algorithm by $\textbf{F-Greedy}$.
\end{restatable}

\Needspace{5\baselineskip}

\begin{restatable}{theorem}{thmgreedylogk}
\label{thm:greedy-final}
\label{thm:greedy-improved-approx}
Given an upper bound $R$ on the maximum cluster radius, there exists an algorithm that runs in time $O(n^2\log k + nk^2)$ and outputs a clustering $\mathcal{C} = \{C_1, \dots, C_k\}$ with respective radii $\{r_1, \dots, r_k\}$ such that $\sum_{i=1}^k r_i \leq O(\log k) \cdot \opt^R_{\SoRbrief}$, and $\max_{i \in [k]} r_i \leq 5R$. We denote this algorithm by \textbf{I-Greedy}.
\end{restatable}

We note that constant-factor guarantees comparable to those known for SoR can also be achieved for BRSoR; however, the resulting algorithms run in polynomial time but with a large exponent, and fall outside the scope of this work on scalable approaches. For completeness, we include an adaptation of the LP-based approach 
in Appendix~\ref{app:lp-based}.

\begin{restatable}{theorem}{thmlp}
\label{thm:lp}
    Given an upper bound $R$ on the maximum cluster radius, for any $0 < \epsilon \leq 9$, there exists an algorithm that runs in time $O(n^{3 + \frac{18}{\eps}} \log n)$ and outputs a clustering $\mathcal{C} = \{C_1, \dots, C_k\}$ with respective radii $\{r_1, \dots, r_k\}$ such that $\sum_{i=1}^k r_i \leq (3.504 + \eps) \cdot \opt^R_{\SoRbrief}$, and $\max_{i \in [k]} r_i \leq 5R$.
\end{restatable}

\cref{tab:alg-summary} summarizes the guarantees of our algorithms.

\begin{table}[htbp]
    \centering
    \begingroup
    \fontsize{9}{11}\selectfont
    \rmfamily
    \setlength{\tabcolsep}{1mm}
    \renewcommand{\arraystretch}{1.35}
    \begin{tabular}{@{}ccccc@{}}
        \toprule
        \textbf{Algorithm}
        & \textbf{Approximation Factor}
        & \textbf{Max Radii}
        & \textbf{Runtime}
        & \textbf{Ref.} \\
        \midrule
        D-Greedy
        & $O\left(\frac{\log n}{\varepsilon}\right)$
        & $(2+\varepsilon)R$
        & $O(n^3)$
        & Section \ref{sec:warmup-greedy} \\

        F-Greedy
        & $O\left(\frac{\log n}{\eps}\right)$
        & $(2+\eps)R$
        & $O(n k \log^3 n + k^3)$
        & Section \ref{sec:near-linear} \\

        I-Greedy
        & $O(\log k)$
        & $5R$
        & $O(n^2 \log k + nk^2)$
        & Section \ref{sec:log-k} \\

        LP-based
        & $3.504 + \varepsilon$
        & $5R$
        & $O(n^{3 + \frac{18}{\varepsilon}} \log n)$
        & Appendix \ref{app:lp-based} \\

        \bottomrule
    \end{tabular}
    \endgroup
    \caption{Summary of our algorithms.}
    \label{tab:alg-summary}
\end{table}

We extend our framework to an $\ell_p$-type objective that interpolates between SoR and $k$-center.
Given a clustering with centers $C$ and induced radii $\{r(c)\}_{c\in C}$, we define the $\mathrm{SoR}^{p}$ cost as $(\sum_{c\in C} r(c)^p)^{1/p}$.
We show that the bounded radius variant of the problem admits an $O(\log^{1/p} n)$-approximation algorithm running in $\widetilde{O}(nk+k^3)$ time.

\begin{restatable}{theorem}{thmgreedypnorm}
\label{thm:greedy-linear-higher-norms}
For each fixed $p \geq 1$, given an upper bound $R$ on the maximum cluster radius and a parameter $0 < \eps \leq 1$, there exists a randomized algorithm that, with high probability, runs in time $O(nk \log^3 n + k^3)$ and outputs a clustering $\mathcal{C}=\{C_1, \cdots, C_k\}$ with respective radii $\{r_1, \dots, r_k\}$ such that $\big(\sum_{i=1}^k r^p_i\big)^{{1}/{p}} \leq O(\frac{1}{\eps}\log^{{1}/{p}} n) \cdot \opt^R_{\SoRbrief^p}$, 
and $\max_{i \in [k]} r_i \leq (2+\eps)R$.
\end{restatable}

\subsubsection{Paper Organization} In Section~\ref{sec:related} we provide an overview of the related work. Section~\ref{sec:conflicting} discusses the inconsistency between $k$-center and sum-of-radii clustering and proves \cref{thm:conflict,thm:conflict-euclidean}. In Section~\ref{sec:algorithms}, we introduce bounded-radius sum-of-radii clustering and present the algorithms D-greedy (\cref{thm:warmup}), F-greedy (\cref{thm:greedy-linear}), and I-greedy (\cref{thm:greedy-final}). The generalization of these algorithms to the $\ell_p$-norm type objectives and the proof of \cref{thm:greedy-linear-higher-norms} are available in Appendix~\ref{app:pnorm}. Finally, \cref{sec:experiments} and Appendix~\ref{app:more-exp} provide a detailed experimental study of F-greedy that demonstrates its scalability on high-dimensional, massive datasets while achieving performance close to the optimal solution.

\subsection{Related Work}
\label{sec:related}
Clustering has been investigated under a wide range of objectives and models. We highlight a few related settings below.

\paragraph{Sum-of-radii clustering.}
The objective was introduced by~\citet{doddi2000approximation}, who gave a
bicriteria polynomial-time algorithm that opens $O(k)$ clusters with cost
$O(\log(n/k))$ times the optimum for $k$ clusters; for the closely related
sum-of-diameters version they also showed that, with exactly $k$ clusters, no
polynomial-time algorithm attains a factor below $2$ unless $\mathrm{P}=\mathrm{NP}$.
\citet{charikar2001clustering} gave the first polynomial-time constant-factor
approximation with at most $k$ clusters: a primal-dual algorithm achieving
ratio $3.504$. The factor was later improved to $3.389$
by~\citet{friggstad2022improved} and to $3+\eps$ by~\citet{buchem2024}.
For general metrics, \citet{gibson2010metric} gave a randomized algorithm
running in $n^{O(\log n\,\log \Delta)}$ time, where $\Delta$ is the aspect
ratio; via a discretization reduction this yields a QPTAS. They also proved
NP-hardness for shortest-path metrics of weighted planar graphs and for metrics
of constant doubling dimension. In fixed-dimensional Euclidean space, stronger
polynomial-time guarantees are known~\citep{gibson2012clustering,behsaz2015minimum}.
Closer to our scalability focus, \citet{henzinger2020dynamic} maintain a
constant-factor solution under point insertions and deletions.
The problem has also been studied extensively in the fixed-parameter tractable
(FPT) setting, including capacitated and fair
variants~\citep{inamdar2020capacitated,bandyapadhyay2023fpt,jaiswal2024fpt,%
chen2024parameterized,carta2024fpt,filtser2024fpt,banerjee2025improved,%
bandyapadhyay2025mergeable}, and in generalizations such as minimizing the sum
of $p$-th powers of the radii for fixed $p\ge 1$~\citep{bilo2005geometric,herold2025clustering}.
Constant-factor approximations are also available for $k$-center, $k$-median,
and $k$-means; unlike sum-of-radii, however, these objectives are APX-hard~%
\citep{gonzalez1985clustering,arya2001local,kanungo2002local}, whereas the QPTAS
above shows sum-of-radii is not (unless NP has quasi-polynomial-time algorithms).

\paragraph{Balancing multiple objectives.} Several prior works have addressed problems involving multiple clustering objectives. Among them,~\citet{alamdari2018bicriteria} study the combination of $k$-center and $k$-median objectives. Specifically, while they prove that any algorithm attempting to approximate $k$-median and $k$-center simultaneously must have an approximation guarantee of $\Omega(\sqrt{n})$ for at least one of these objectives (where $n$ is the size of input), they also show that it is possible to achieve an $O(1)$-approximation for any convex combination of $k$-center and $k$-median.

More recently,~\citet{arutyunovaapproximately} introduced Pareto-optimal algorithms for approximating pairs of clustering objectives, including $k$-center, $k$-median, $k$-means, and sum-of-radii. Formally, given a set of points $P$ and two $k$-clustering objectives $f_1$ and $f_2$, a clustering $C$ is said to be dominated by another clustering $C'$ if: (1) for both $i = 1, 2$, $f_i(C', P) \leq f_i(C, P)$, and (2) for at least one $i$, the inequality is strict. It is important to note that this approach differs from simultaneously approximating two clustering objectives, as the latter compares the solution's costs to the respective optimal solutions for each objective. 

\paragraph{Constrained clustering.}
Constrained clustering augments classical objectives with additional requirements on the solution structure.
Examples include \emph{capacitated} variants, which limit the number of points assigned to each center (e.g.,~\citep{aardal1995capacitated,an2017lp}), and formulations motivated by \emph{individual fairness} (e.g.,~\cite{jung2020service,mahabadi2020individual,negahbani2021better,vakilian2022improved,bajpai2021revisiting,bateni2024scalable,ebbens2025subquadratic}).
Our setting is related, as imposing a radius bound can be seen as enforcing a worst-case service guarantee.
However, most prior work on constrained clustering centers on $k$-center, $k$-median, or $k$-means objectives, and comparatively little is known about optimizing the sum-of-radii objective under explicit radius constraints.

%% file: Sections/Hardness.tex
\section{Conflicting Objectives of Sum-of-Radii and $k$-Center}
\label{sec:conflicting}
In this section, we demonstrate that the sum-of-radii and $k$-center objectives are fundamentally inconsistent, meaning that it is not feasible to approximate both objectives within a small factor simultaneously.

\begin{definition}
Given a metric space $X = (P,d)$, a clustering $\mathcal{C}:= (C_1, \dots, C_k)$ with respective radii $r_1, \cdots, r_k$ is an $(\alpha, \beta)$-simultaneous approximation for $k$-center and sum-of-radii clustering objectives if $\max_{i} r_i \leq \alpha \cdot \opt_{\kcenter}$ and $\sum_{i} r_i \leq \beta \cdot \opt_{\SoRbrief}$,
where $\opt_{\kcenter}$ and $\opt_{\SoRbrief}$ respectively denote the optimal $k$-center and sum of radii clustering costs of $P$.  
\end{definition}

\subsection{General Metrics Spaces}

\thmconflict*
\begin{proof}
    Assume the algorithm is allowed to open up to $\gamma k$ clusters for fixed constant $\gamma \geq 1$ where $\gamma k$ is an integer. Let $c = 2 \alpha$. Consider the following instance: it consists of a designated point $m$, and for each $1 \leq i \leq k-1$, $\gamma k - 1$ points $s_{i,1}, \cdots, s_{i,\gamma k-1}$, each located at a distance $\Delta$ from $m$ and $\frac{\Delta}{c}$ from each other. Additionally, there are points $o_1, \cdots, o_{k-1}$, where each $o_i$ is at a distance $\frac{\Delta}{c}$ from $s_{i,r}$ for $1 \leq r \leq \gamma k-1$.

Since the distance from $m$ to every other point is $\Delta$, and all other distances are $\frac{\Delta}{c}$, the triangle inequality is satisfied up to this point.
The remaining distances are determined by the shortest-path distance metric using the specified distances. For a visual representation, see Figure~\ref{fig:inconsistent-instance}. For convenience, we define $S_i \coloneqq \{o_i, s_{i,1}, \cdots, s_{i,\gamma k-1}\}$. 

\begin{figure}[t]
    \centering
    \includegraphics[width=0.5\textwidth]{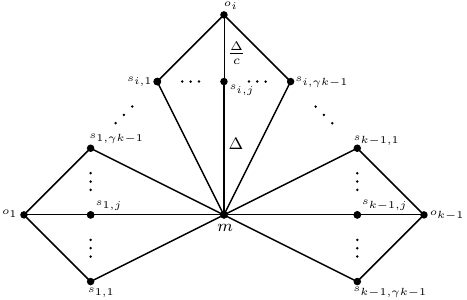}
    \caption{An instance demonstrating the conflict between simultaneous approximations for the sum-of-radii and $k$-center objectives, where, for any algorithm, the product of its approximation factors for these two objectives is $\Omega(k)$.}
    \label{fig:hard-instance}
    \label{fig:inconsistent-instance}
\end{figure}
\medskip

First, consider the clustering $\mathcal{C} \coloneqq (C_1, \cdots, C_k)$ such that for every $i \in \{1, \cdots, k-1\}$, $C_i = S_i$ and $C_k = {m}$. The $k$-center cost of $\mathcal{C}$ is $\frac{\Delta}{c}$; hence, $\opt_{\kC} \leq \frac{\Delta}{c}$. 
Next, consider the clustering $\mathcal{C}' \coloneqq (C'_1, \cdots, C'_k)$, where for every $i \in \{1, \cdots, k-1\}$, $C'_i = {o_i}$, and $C'_k$ contains the remaining points, i.e., the set $\{m, s_{1,1}, \cdots, s_{1,\gamma k-1}, \cdots, s_{k-1,1}, \cdots, s_{k-1,\gamma k-1}\}$. The sum-of-radii cost of $\mathcal{C}'$ is $\Delta$, so $\opt_{\SoRbrief} \leq \Delta$.

\medskip
Now, suppose that a clustering $\mathcal{C}^*$ is an $(\alpha, o(k/\alpha))$-simultaneous approximate clustering with respect to the $k$-center and sum-of-radii objectives. 
If $m$ belongs to a cluster in $\mathcal{C}^*$, no other point can belong to this cluster; otherwise, the $k$-center cost of $\mathcal{C}^*$ would be at least $\Delta$. Since $\alpha < c$, such a clustering would fail to satisfy the $(\alpha, o(k/\alpha))$-simultaneous approximation property. Similarly, no two points $p \in S_i$ and $q \in S_j$ can belong to the same cluster when $i \neq j$.

Moreover, since we are limited to opening at most $\gamma k$ clusters in $\mathcal{C}^*$ and one cluster must contain only the point $m$, for every $i \in \{1, \cdots, k-1\}$, at least one pair of points in $S_i$ must belong to the same cluster in $\mathcal{C}^*$. Such a cluster would have a radius of at least $\frac{\Delta}{c}$. Since no cluster contains points from different $S_i$ and $S_j$, this implies that at least $k-1$ clusters have a radius of at least $\frac{\Delta}{c}$.
This, in turn, implies that the sum-of-radii value of $\mathcal{C}^*$ is at least $(k-1) \cdot \frac{\Delta}{c} = \Omega\left(\frac{k}{\alpha}\right) \cdot \Delta$. Since $\opt_{\SoRbrief} \leq \Delta$, $\mathcal{C}^*$ is not an $o(k/\alpha)$-approximation for the sum-of-radii objective.

\medskip
Therefore, any $\alpha$-approximation algorithm for $k$-center has an approximation guarantee of $\Omega(k/\alpha)$ for the sum-of-radii objective.
\end{proof}

Similarly, the impossibility result extends to simultaneously approximating the $k$-center and sum-of-$\text{radii}^p$ objectives for any $p \geq 1$. A similar analysis of the instance in Figure~\ref{fig:inconsistent-instance} shows that any $\alpha$-approximation for $k$-center with $\alpha = O(k^{1/p})$ cannot achieve better than an $\Omega(k^{1/p} / \alpha)$-approximation for the sum-of-$\text{radii}^p$ objective. Notably, as $p \to \log k$, the two objectives converge to within a constant factor, making the problem easier to approximate. 

\subsection{Euclidean Space}
For the Euclidean space, using the JL dimensionality reduction lemma~\citep{johnson1984extensions}, it is straightforward to verify that the instance in Figure~\ref{fig:hard-instance} can be embedded into a Euclidean space with $d = \Omega(\log n)$. However, it remains an open question whether a simultaneous approximation is achievable in a low-dimensional Euclidean space.

\thmconflicteuclidean*
\begin{proof} Assume the algorithm is allowed to open up to $\gamma k$ clusters for fixed constant $\gamma \geq 1$ where $\gamma k$ is an integer.
First, we describe an instance $\mathcal{I}$ in $\mathbb{R}^d$ whose optimal $k$-center clustering has a cost of at most one. Then, we show that if an algorithm returns a clustering $\mathcal{C}$ of $\mathcal{I}$ with an $\alpha$-approximation guarantee for the $k$-center objective, where $\alpha = O(1)$, its approximation guarantee for the sum-of-radii objective on $\mathcal{I}$ is $\Omega(k^{1-1/d})$.

\medskip
Consider a $d$-dimensional sphere $B$ of radius $c$, where $c > \alpha >1$ is a fixed integer constant. Pack $B$ with the maximum possible number of disjoint smaller spheres, each of radius $1/c$, and use the centers of these smaller spheres as the points in the instance $\mathcal{I}$. Moreover, add the center of $B$ to $\mathcal{I}$ as a point. This packing results in a total of $n = \beta c^{2d}$ points, where $\beta$ is a fixed constant that depends only on $d$.

Any sphere of radius $\alpha$ can intersect at most $(\alpha c + 1)^d$ of the described spheres of radius $1/c$. Thus, it contains at most $(\alpha c + 1)^d = O(c^d)$ points in $\mathcal{I}$. Additionally, let $\eta c^d$, for some constant $\eta$ that only depends on $d$, represent the minimum number of spheres of radius $1$ required to completely cover $B$, and set $k = \eta c^d$.

\medskip
In the described instance $\mathcal{I}$, a clustering that selects the single cluster $B$ has a sum-of-radii value of $c$, so $\opt_{\SoRbrief}(\mathcal{I}) \leq c = O(k^{1/d})$. Furthermore, by the choice of $k$, $\opt_{\kC}(\mathcal{I}) \leq 1$.  


For a fixed constant $\gamma$, $\gamma k$ clusters with radii at most $(\frac{\beta}{4\gamma \eta})^{1/d}$ can cover at most $\gamma k c^d \cdot ((\frac{\beta}{4 \gamma \eta})^{1/d} + 1/c)^d
$ points. For sufficiently large $c$, this bound is at most $2\gamma k \cdot \frac{\beta}{4\gamma \eta} \cdot c^{d} = \frac{\beta}{2} \cdot c^{2d} = \frac{n}{2}$.

\smallskip
Therefore, at least half of the points should be covered by clusters with radius larger than $(\frac{\beta}{4 \gamma \eta})^{1/d}$. Since any cluster in $\mathcal{C}$, that is an $\alpha$-approximate $k$-center clustering of $\mathcal{I}$, has radius at most $\alpha$ and covers at most $(\alpha c +1)^d$ points in $\mathcal{I}$, at least $({\frac{\beta}{2} \cdot c^{2d}})/ {(\alpha c + 1)^d} = \rho c^d$ of  clusters in $\mathcal{C}$ has radius at larger than $(\frac{\beta}{4 \gamma \eta})^{1/d}$, where $\rho$ is a fixed constant that only depends on $d$, .
Hence, the $\SoR$ clustering cost of $\mathcal{C}$ on $\mathcal{I}$ is at least $\rho c^d \cdot (\frac{\beta}{4 \gamma \eta})^{1/d} = \Omega(c^d)$. However, since $\opt_{\SoRbrief}(\mathcal{I}) \leq c$, the approximation guarantee of $\mathcal{C}$ for $\SoR$ is $\Omega(c^{d-1}) = \Omega(k^{1-\frac{1}{d}})$.
\end{proof}

 Finally, a similar impossibility result holds for simultaneously approximating the $k$-center and $\text{SoR}^p$ objectives in Euclidean space: any $O(1)$-approximation for $k$-center (even with $O(k)$ centers) cannot achieve better than an $\Omega(k^{1/p - 1/d})$-approximation for the $\text{SoR}^p$ objective.

%% file: Sections/Logarithmic-Approx.tex
\section{Bounded Radius Sum-of-Radii Clustering}
\label{sec:algorithms}
Since an $(O(1),o(k))$-simultaneous approximation for $k$-center and SoR is impossible, we instead study a closely related clustering problem defined as follows:
\begin{definition}[\bf Bounded Radius Sum-of-Radii Clustering]\label{def:bounded-SoR} 
Given a metric space $X = (P,d)$ and an upper bound $\R$ on the maximum permissible radius, the goal of \emph{Bounded Radius SoR (BRSoR)} is to output a clustering $\mathcal{C} :=(C_1, \cdots, C_k)$ of $P$ with respective radii $(r_1, \cdots, r_k)$ such that for every $i\in [k]$, $r_i \le \R$, and $\sum_{i} r_i$ is minimized.
\end{definition}

We denote the optimal cost of SoR clustering with a radius bound $R$ as $\opt^R_{\SoRbrief}$ throughout the paper. Since the bound $R$ implies an upper bound on the $k$-center objective of the given instance, we always assume $R \geq \opt_{\kC}$; otherwise, no feasible solution exists.

\medskip
We begin in Section~\ref{sec:warmup-greedy} with a simple $O(\log n)$-approximation greedy algorithm that illustrates the main ideas but has weaker guarantees and higher running time. 
In Section~\ref{sec:near-linear}, we present our main algorithm, which runs in $O(nk\log^3 n + k^3)$ time and achieves the same approximation factor; the runtime is near-linear in typical regimes such as $k=\tilde{O}(1)$. 
Finally, Section~\ref{sec:log-k} shows how to improve the approximation guarantee to $O(\log k)$.


\subsection{Warmup: $(O(1), O(\log n))$-Bicriteria Approximation Algorithm}\label{sec:warmup-greedy}
In this section, we present the following bicriteria approximation for bounded-radius SoR clustering. 

\thmgreedytightviol*

Note that, since it is NP-hard to approximate metric $k$-center within a factor better than $2$, it is also NP-hard to obtain any bounded-factor approximation for the SoR objective while violating the radius constraint by a factor strictly smaller than $2$. 
Consequently, our guarantee is essentially tight with respect to the \emph{radius-violation factor}.

In fact, we prove a general theorem that we use to derive Theorem~\ref{thm:warmup}.

\begin{restatable}{theorem}{mergingtheorem}
\label{thm:greedy-log-generalized}
Let $R>0$ be a radius bound. 
Suppose we are given a feasible clustering $\mathcal{C}_0$ of $P$ with $m := |\mathcal{C}_0| \ge k$, maximum radius at most $R_0$, and sum-of-radii cost $\Gamma_0$.

Then, for any $0<\eps\le 1$, there is an algorithm (See Algorithm \ref{alg:warmup}) running in time $O(m^2 n)$ that produces a $k$-clustering $\mathcal{C}$ satisfying
$\max_{C\in \mathcal{C}} r(C) \le 2R + \max\{R_0,\eps R\}$, whose SoR cost is at most  $O(\frac{1}{\eps}\left(\Gamma_0 + \log(m-k+1)\cdot \opt^R_{\SoRbrief}\right))$.
\end{restatable}

\begin{proof}[Proof of Theorem~\ref{thm:warmup}]
By choosing $\mathcal{C}_0$ as the trivial clustering of $n$ singleton clusters, each with radius $0$ and centered at its respective point, Theorem~\ref{thm:greedy-log-generalized} implies Theorem~\ref{thm:warmup}.
\end{proof}

Next, we provide some remarks about Theorem~\ref{thm:greedy-log-generalized}. Notably, the cost $\Gamma_0$ in the theorem can be substituted with the sum of the radii of the $k$ largest clusters in the initial clustering $\mathcal{C}_0$, which may be much smaller than $\Gamma_0$ in practical applications. Furthermore, because the greedy algorithm, as we describe next, only merges clusters during its execution, it ensures that points initially grouped in the same cluster remain together in the final clustering. This property makes the algorithm particularly well-suited for scenarios with additional constraints. For instance, in fair clustering---{\em where each cluster is required to maintain some balance between points from different groups}---algorithms often start with an initial clustering (referred to as \emph{fairlets}) consisting of significantly more than $k$ clusters. These fairlets are then merged to form $k$ clusters while controlling the final clustering cost; see, e.g.,~\citep{chierichetti2017fair,backurs2019scalable,dai2022fair}. 
The greedy algorithm described in Theorem~\ref{thm:greedy-log-generalized} can be directly applied to address the fair sum-of-radii clustering problem, starting from an approximate fairlet decomposition of the input.



\paragraph{Description of the Greedy Algorithm.}
Our algorithm adapts the greedy merging paradigm of \citet{charikar2001clustering} to the bounded-radius setting.
As in the setting of Theorem~\ref{thm:greedy-log-generalized}, it starts from an initial clustering $\mathcal{C}_0$ (possibly with $|\mathcal{C}_0|>k$), where $R_0$ denotes the maximum radius of a cluster in $\mathcal{C}_0$, and repeatedly merges clusters until at most $k$ clusters remain.
We maintain two collections: an \emph{active} set $\mathcal{C}$ of clusters that can still be merged, and a \emph{frozen} set $\mathcal{F}$ of clusters that are committed to the output.
Each cluster is represented by a center and a radius, and the goal is to keep the total radius small while preventing any cluster from becoming too large.

In each iteration, the algorithm selects the most cost-effective merge among the active clusters.
If the merged cluster has radius at most $\max\{R_0,\eps R\}$, we keep it in $\mathcal{C}$ and continue.
Otherwise, we \emph{freeze} it: we expand it to radius $\max\{R_0,\eps R\}+2R$, add it to $\mathcal{F}$, and remove from $\mathcal{C}$ all clusters fully covered by this frozen ball. Once a cluster is added to $\mathcal{F}$, it will not be merged or removed in later iterations.
The algorithm terminates when $|\mathcal{C}|+|\mathcal{F}|\le k$ and we output $\mathcal{C}\cup\mathcal{F}$.

More formally, for every $i \in P$, let $S_i(r)$ denote the set of cluster centers in $\mathcal{C}$ within a distance of at most $r$ from $i$, and let $n_i(r)$ denote a lower bound on the decrement in the number of clusters in $\mathcal{C} \cup \mathcal{F}$ after merging all clusters whose centers belong to $S_i(r)$ into one cluster. Specifically, $n_i(r) = \min(|S_i(r)| - 1, |\mathcal{C}| + |\mathcal{F}| - k)$.

In each iteration, the greedy algorithm picks the most ``cost-efficient'' cluster merge specified by $(i^*,r_i^*)$, among all possible choices of $i\in P'$ and $r\le 2R$, where $P'$ denotes the set of centers of the clusters in $\mathcal{C}$ at the start of this iteration. More precisely, this is the pair that minimizes ${r}/{n_i(r)}$. Then, all clusters in $S_{i^*}(r_i^*)$ are removed from $\mathcal{C}$, and merged into a single cluster $T_{i^*} = \bigcup_{j\in S_{i^*}(r^*_i)} C_j$. Consequently, we define $R_i^*$ to denote the furthest distance of any point in $T_{i^*}$ from $i^*$; $R^*_i = \max_{v\in T_{i^*}} d(i^*, v)$. 

Let $R' = \max(\eps R, R_0)$. Now, two cases may happen, either $R^*_i \le R'$, or $R^*_i > R'$. In the former case, we can simply add the newly  formed cluster, corresponding to $T_{i^*}$, to $\mathcal{C}$ and proceeds to the next iteration (if needed). In the latter case, however, we construct a cluster $F_{i^*}$ centered at $i^*$ with radius exactly $R' + 2R$ and add it to the collection of clusters $\mathcal{F}$. Moreover, we remove all clusters in $\mathcal{C}$ that lie entirely inside $F_{i^*}$. 

Once the algorithm terminates and we are left with at most $k$ clusters in $\mathcal{C} \cup \mathcal{F}$, we simply return the centers in $\mathcal{C} \cup \mathcal{F}$ together with their respective radii as our final clusters. 

The key departure from \citet{charikar2001clustering} is this freezing step.
Their procedure keeps all clusters mergeable throughout, whereas we permanently commit oversized merges and prune covered clusters, which enforces controlled radius violation and yields the bicriteria guarantee.

\begin{algorithm}[t]
\caption{A greedy algorithm for consolidating clusters into at most $k$ clusters.}
\label{alg:warmup}
\begin{algorithmic}[1]
\State {\bfseries Input:} $R, k, \mathcal{C}_0, R_0, \eps$
    \State{\bf initialize} $\mathcal{F} = \emptyset, \mathcal{C} = \mathcal{C}_0, R' = \max(\eps R, R_0)$  
    \While{$|\mathcal{C}| + |\mathcal{F} | > k$}
        \State $P' = \text{centers of the clusters in } \mathcal{C}$.
        \State{$(i^*, r_i^*) \gets \text{arg\,min}_{i,r}  \frac{r}{n_i(r)}$}  \Comment{$\forall i \in P'$ and $r \leq 2R$, where $n_i(r) \ge 1$} \label{ln:greedy-choice}
        \State \Comment{$S_i(r) = \{c\in \mathcal{C} \;|\; d(c,i) \le r\}$}
        \State \Comment{$n_i(r) = \min (|S_i(r)|-1, |\mathcal{C}| + |\mathcal{F}| - k)$}
        \State $T_{i^*} \gets \bigcup_{j\in S_{i^*}(r_i^*)}C_j$,\; $R^*_i\gets \max_{v\in T_{i^*}}d(i^*, v)$
        \State $\mathcal{C} \gets \mathcal{C} \setminus S_{i^*}(r_i^*)$
        \If{$R_i^* > R'$}
            \State $\mathcal{F} \gets \mathcal{F} \cup \{F_{i^*} := (i^*, R' + 2R)\}$
            \State {\bf remove} any cluster completely included in $F_{i^*}$ \label{ln:pruning-logn}
        \Else
            \State $\mathcal{C} \gets \mathcal{C} \cup \{C_{i^*} := (i^*, R_i^*)\}$
        \EndIf
    \EndWhile
    \State \textbf{return} clusters in $\mathcal{C} \cup \mathcal{F}$
\end{algorithmic}
\end{algorithm}

\medskip
We show that Algorithm~\ref{alg:warmup} terminates and finds a $k$-clustering with sum-of-radii cost $O((\Gamma_0 + \log(|\mathcal{C}_0|- k+1)\cdot \opt^R_{\SoRbrief})/\eps)$, while ensuring that the maximum cluster radius is at most $R' + 2R$. First, we show some useful structure of the collections $\mathcal{C}$ and $\mathcal{F}$ that algorithm maintains throughout its run. 
Let $(\mathcal{C}^t, \mathcal{F}^t)$ denote the collection of clusters constructed by the greedy algorithm, Algorithm~\ref{alg:warmup}, at the end of iteration $t$, and let $\mathcal{C}^*$ denote an optimal sum-of-radii clustering of $P$ with radius bound $R$. Recall the optimal solution cost is denoted by $\opt^R_{\SoRbrief}$.

\begin{claim}\label{clm:CClusters}
    The radius of any cluster in $\mathcal{C}^t$ is at most $R'$.
\end{claim}
\begin{proof}
    This property trivially holds at the start of the algorithm.  Furthermore, during any iteration, if a cluster's radius exceeds $R'$, it will not be added to $\mathcal{C}$. Instead, a new cluster with a radius of $R' + 2R$ will be added to $\mathcal{F}$. Therefore, this property is maintained throughout the algorithm.
\end{proof}

\begin{claim}\label{clm:ClusterCenters}
The cluster centers of $\mathcal{F}^{t+1} \cup \mathcal{C}^{t+1}$ is a subset of the cluster centers of $\mathcal{F}^t \cup \mathcal{C}^t$.
\end{claim}
\begin{proof}
    Let $P' = \text{centers of the clusters in } \mathcal{C}^t$. Since line~\ref{ln:greedy-choice} only considers $i \in P'$, the new cluster added to $\mathcal{C}^{t+1} \cup \mathcal{F}^{t+1}$ is centered at some point in $P'$. 
    
    Since the algorithm does not create a cluster with a center outside $\mathcal{C}^t$, the cluster centers of $\mathcal{F}^{t+1} \cup \mathcal{C}^{t+1}$ is a subset of the cluster centers of $\mathcal{F}^t \cup \mathcal{C}^t$.
\end{proof}

\begin{claim}
    \label{clm:FCdistance}
    Consider an iteration $t$ of the greedy algorithm. For every pair of centers $f \in \mathcal{F}^t$ and $c \in \mathcal{C}^t$, $d(f, c) > 2R$. 
\end{claim}

\begin{proof}
    Suppose, for the sake of contradiction, that there exist two centers $f \in \mathcal{F}^t$, $c \in \mathcal{C}^t$ such that $d(f, c) \leq 2R$. Let $t' < t$ be the iteration that $f$ was added as a center to $\mathcal{F}$. By Claim \ref{clm:ClusterCenters} and the fact that once a  cluster is added to $\mathcal{F}$, it is never removed from it, we see $c$ must be a center in $\mathcal{C}^{t'}$.  Let $r$ denote the radius of this 
cluster. By Claim~\ref{clm:CClusters}, we have $r \le R'$.

At the end of iteration $t'$, the algorithm removes from $\mathcal{C}$ every 
cluster that is fully contained in $(f, R' + 2R)$. Hence, 
any cluster remaining in $\mathcal{C}$ after iteration $t'$ must contain at 
least one point outside $(f, R' + 2R)$.

However, since $d(f,c) \le 2R$ and $r \le R'$, every point in the cluster 
$(c,r)$ lies within distance at most $2R + R'$ from $f$. Therefore, the 
entire cluster $(c,r)$ is contained in $(f, R' + 2R)$ and would have been 
removed at the end of iteration $t'$, contradicting the assumption that $c$ 
is present as a cluster center at iteration $t$.

Thus, by contradiction, such pair of centers does not exist.
\end{proof}

\begin{claim} \label{clm:FUnique} Consider an iteration $t$ of the greedy algorithm. For every pair of centers $f_1, f_2$ in $\mathcal{F}^t$, $d(f_1, f_2) > 2R$. \end{claim}

\begin{proof}
consider two pair of centers
$f_1, f_2 \in \mathcal{F}^t$. Without loss of generality, assume that $f_1$ is added to $\mathcal{F}$ 
before $f_2$, at iteration $t' < t$.

By Claim~\ref{clm:ClusterCenters}, at iteration $t'$ the point $f_2$ is the 
center of a cluster in $\mathcal{C}^{t'}$. By applying Claim \ref{clm:FCdistance}, we see $d(f_1, f_2) >2R$ which concludes the proof.
\end{proof}

\begin{claim}
\label{clm:FBound}
    Consider an iteration $t$ of the greedy algorithm, $|\mathcal{F}^t| \leq k$ and thus, the greedy algorithm terminates with at most $k$ clusters.
\end{claim}
\begin{proof}
    Consider the optimal clustering $\mathcal{C}^*$, and assume $k'$ centers of the clusters in $\mathcal{C}^*$ are within distance at most $R$ from the centers of $\mathcal{F}^t$. Firstly, since $\mathcal{C}^*$ covers all points, for every center $f$ in $\mathcal{F}^t$, there is at least one center $c$ in $\mathcal{C}^*$ at distance at most $R$ from $f$.

    No center $f' \neq f$ in $\mathcal{F}^t$ is at distance at most $R$ from $c$ as otherwise we have $d(f, f') \leq d(f, c) + d(c, f') \leq 2R$ by triangle inequality. This contradicts Claim \ref{clm:FUnique}. 

    Therefore, we establish $|\mathcal{F}^t| \leq k' \leq k$ as $\mathcal{C}^*$ uses at most $k$ clusters.

    Now, we show the algorithm always terminates with at most $k$ clusters. Assume $|\mathcal{F}^t| + |\mathcal{C}^t| > k$, we show the algorithm will reduce the number of clusters in the next iteration. The following cases can occur:
    \begin{itemize}
        \item \textbf{Case 1: $|\mathcal{F}^t| < k$} Since $|\mathcal{F}^t| + |\mathcal{C}^t| > k$, we have $|\mathcal{C}^t| \geq 2$. Consider the $k-k'$ clusters in $\mathcal{C}^*$ not within distance $R$ of centers of the clusters in $\mathcal{F}^t$. Since $|\mathcal{F}^t| \leq k'$ and $|\mathcal{F}^t| + |\mathcal{C}^t| > k$, we must have $|\mathcal{C}^t| > k- k'$. Thus, by the pigeonhole principle, one of these $k-k'$ cluster contains at least $2$ centers from $\mathcal{C}^t$. Since the clusters in $\mathcal{C}^*$ have a radius of at most $R$, this gives a valid choice in the greedy algorithm to merge the clusters in $\mathcal{C}^t$ with a bounded value of $\frac{r}{n_i(r)}$. Therefore, the minimized of this ratio is also bounded and thus, reduces the total number of clusters.

        Note that we minimize the ratio 

        \item \textbf{Case 2: $|\mathcal{F}^t| = k$.} Let $p$ be the center of an arbitrary cluster in $\mathcal{C}^t$, the exists one center $c$ in the optimal clustering $\mathcal{C}^*$ that covers $p$, thus, $d(p, c) \leq R$. 

        We argue $c$ can not be at distance at most $R$ from any cluster center $f$ in $\mathcal{F}^t$, otherwise, by triangle inequality we have $d(p, f) \leq d(p, c) + d(c, f) \leq 2R$ which contradicts Claim \ref{clm:FCdistance}. This implies $k'$, the number of cluster center in $\mathcal{C}^*$ at distance at most $R$ from a cluster center in $\mathcal{F}^t$, is at most $k-1$. However, we already established this implies $|\mathcal{F}^t| \leq k' \leq k-1$ which is a contradiction. Therefore, this case can not happen.
    \end{itemize}
\end{proof}

Next, we present two key lemmas that bound the ``quality'' of the cluster picked in each iteration and the overall clustering cost in terms of the radius of the cluster picked in each iteration. 

\begin{lemma}
\label{lem:ratioBound}
    Consider an iteration $t$ of Algorithm~\ref{alg:warmup} and let $i^*$ and $r^*$ be respectively the point and radius minimizing the ratio $\frac{r}{n_{i}(r)}$ with $r \leq 2R$ in this iteration. Then, $\frac{r^*}{n_{i^*}(r^*)} \leq 2 \frac{\opt^R_{\SoRbrief}}{(|\mathcal{F}^t| + |\mathcal{C}^t| - k)}$.
\end{lemma}

\begin{proof} Let $P'$ denote the sets of centers of $\mathcal{C}^t$ and assume that $k_2$ centers of the optimal clustering $\mathcal{C}^*$ are within distance $R$ of a center in $\mathcal{F}^t$.
    By Claim \ref{clm:FCdistance}, the corresponding $k_2$ clusters to these centers do not cover any center from $\mathcal{C}^t$. Since every point in $P$, in particular, every center in $\mathcal{C}^t$, is covered by a cluster in $\mathcal{C}^*$, the remaining $k_1 = k - k_2$ clusters of $\mathcal{C}^*$ cover all centers in $\mathcal{C}^t$. Let $\mathcal{C}_1^* \subseteq \mathcal{C}^*$ denote these $k_1$ clusters. Then, one of the following two cases may happen:
    \begin{itemize}[leftmargin=*]
        \item\textbf{Case 1: $\exists (c, r) \in \mathcal{C}_1^*$ s.t. $n_c(r) = |\mathcal{C}_t|+|\mathcal{F}_t|-k$.} Since $r \leq \opt^R_{\SoRbrief}$, we have $r / n_c(r) \leq \opt^R_{\SoRbrief} / (|\mathcal{C}_t|+|\mathcal{F}_t|-k)$. Since the right hand side is finite, we must have $n_c(r) \geq 1$. Thus, at least on point $p \in P'$ exists such that $p \in (c, r)$. Consider the pair $(p, 2r)$ for the optimization problem in line~\ref{ln:greedy-choice}. Note that since $r$ is a radius of a cluster in the optimal BRSoR clustering with radius bound $R$, $2r \le 2R$ so this pair is a valid solution for the optimization problem.
        
        Since $p \in (c, r)$, $n_p(2r) \geq n_c(r)$. Thus, 

        \begin{align*}
            \frac{2r}{n_p(2r)} \leq 2\frac{r}{n_c(r)}  \leq 2 \frac{\opt^R_{\SoRbrief}}{(|\mathcal{F}^t| + |\mathcal{C}^t| - k)}
        \end{align*}

        Therefore, the same upper bound holds for the minimizer of line~\ref{ln:greedy-choice}, $(i^*, r^*)$, too.
        \item\textbf{Case 2: $\forall (c, r) \in \mathcal{C}_1^*, n_c(r) = |S_c(r)| -1$.} Since the cluster in $\mathcal{C}_1^*$ cover all centers in $\mathcal{C}^t$,
        \begin{align*}
           &\sum_{(c, r) \in \mathcal{C}_1^*} n_{c}(r) =
           \sum_{(c, r) \in \mathcal{C}_1^*} (|S_{c}(r_c)|-1) \ge |\mathcal{C}_t| - k_1 
        \end{align*}
        Moreover, by definition, $\sum_{(c, r) \in \mathcal{C}_1^*} r \leq \opt^R_{\SoRbrief}$. 
        Therefore, 
        \begin{align*}
            \frac{r^*}{n_{i^*}(r^*)} = \min_{i\in P', r\le 2R} \frac{r}{n_i(r)}\le 2\min_{(c,r) \in \mathcal{C}_1^*} \frac{r}{n_c(r)} \le 2\frac{\sum_{(c,r) \in \mathcal{C}_1^*} r}{\sum_{(c,r) \in \mathcal{C}_1^*} n_c(r)} \le 2\frac{\opt^R_{\SoRbrief}}{|\mathcal{C}_t|-k_1}.
        \end{align*}
        where the second inequality follows by considering a point $p \in (i^*, r^*) = \argmin_{(c,r) \in \mathcal{C}_1^*} \frac{r}{n_c(r)}$ and taking the pair $(p, 2r^*)$ in the optimization problem in line~\ref{ln:greedy-choice}.
        
        As each center $f$ in $\mathcal{F}_t$ is within a distance $R$ of a center in $\mathcal{C}^*$ and by Claim \ref{clm:FUnique} the pairwise distances between centers in $\mathcal{F}_t$ is more than $2R$, $k_2 \geq |\mathcal{F}_t|$. 
        Therefore, $\opt^R_{\SoRbrief} / (|\mathcal{C}_t| - k_1) \leq \opt^R_{\SoRbrief} / (|\mathcal{F}_t|  + |\mathcal{C}_t| - k)$.
    \end{itemize}
\end{proof}

\begin{lemma}\label{lem:gen-cost}
    Let $(i^*,r^*_{i})$ be the minimizer of  line~\ref{ln:greedy-choice} in iteration $i$ of Algorithm~\ref{alg:warmup}. 
    The sum-of-radii cost of the constructed clustering after $T$ iterations is at most $\frac{2+\eps}{\eps} (\Gamma_0 + \sum_{i = 1}^{T} r^*_{i})$.
\end{lemma}
\begin{proof}
     For every $t\le T$, let $\mathcal{G}^t$ be the set of clusters in $\mathcal{F}^t$ before increasing their radius to $R' + 2R$. First, we show that the total sum of radii of clusters in $\mathcal{C}^T \cup \mathcal{G}^T$ is at most $\Gamma_0 + \sum_{i = 1}^{T} r^*_{i}$.
    
    The proof is by induction. Initially, the claim holds trivially as $\Gamma_0$ is the $\SoR$ cost of $\mathcal{C}_0$. Suppose the claim holds at the end of iteration $t-1 \le T-1$. Now consider iteration $t$ of Algorithm~\ref{alg:warmup}. In this iteration, a subset of clusters in $\mathcal{C}^{t-1}$ merge into a single cluster. Let denote these clusters as $C_{i_1}, \cdots, C_{i_\ell}$ and let $R^*_t \leq r_t^* + \max_{j\in\{1, \cdots, \ell\}} r_{i_j}$ be the new radius. Then, 
    \begin{align*}
        \sum_{(c, r_c)\in \mathcal{C}^t} r_c + \sum_{(g, r_g)\in \mathcal{G}^t} r_g 
        &\le \sum_{(c, r_c)\in \mathcal{C}^{t-1}} r_c - \sum_{j=1}^{\ell} r_{i_j} + R^*_t + \sum_{(g, r_g)\in \mathcal{G}^{t-1}} r_g \\
        &\le \Gamma_0 + \sum_{j=1}^{t-1} r_j^* + (r^*_t + \max_{j\in \{1,\cdots,\ell\}} r_{i_j}) - \sum_{j=1}^{\ell} r_{i_j} \quad\rhd\text{by induction hypothesis}\\
        & \leq \Gamma_0 + \sum_{j=1}^t r_j^*
    \end{align*}   
    We remark that the first line holds as in line~\ref{ln:pruning-logn} of the algorithm, we  may remove clusters from $\mathcal{C}$ other than ${C_{i_1}, \cdots, C_{j_\ell}}$ too.
    And the claim is proved by induction. 
    Now, since every cluster in $\mathcal{G}^T$ has a radius larger than $R_0 \geq \eps R$, setting the radius of these clusters to $R' + 2R$ at most increases the total sum of cluster radii by a factor of $\frac{2+\eps}{\eps}$. Therefore, we have $\sum_{F\in \mathcal{F}^T} r_f \leq \frac{2+\eps}{\eps}\sum_{G\in \mathcal{G}^T} r_g$. Hence,
    \begin{align*}
        \sum_{(c, r_c)\in \mathcal{C}^T} r_c + \sum_{(f, r_f)\in \mathcal{F}^T} r_f & \leq \sum_{(c, r_c)\in \mathcal{C}^T} r_c + (\frac{2+\eps}{\eps}\sum_{(g, r_g)\in \mathcal{G}^T} r_g) \leq \frac{2+\eps}{\eps} \cdot (\Gamma_0 + \sum_{i = 1}^{T} r^*_{i})
    \end{align*}
\end{proof}


Now, we are ready to prove the main theorem of this section. 

\begin{proof}[Proof of \cref{thm:greedy-log-generalized}]
In each iteration of the algorithm, as \cref{lem:ratioBound} implies, $r/n_i(r)$ is finite and at least two clusters are merged; otherwise, the corresponding $r/n_i(r)$ value becomes infinity. Hence, at the end of each iteration the number of clusters in $\mathcal{C}$ and $\mathcal{F}$ decreases by at least one. Hence, the algorithm terminates after $T \le |\mathcal{C}|-k$ iterations and each iteration runs in polynomial time.

Next, we bound the sum-of-radii cost of the output clustering.    
\begin{align*}
    \sum_{(c, r) \in \mathcal{C} \cup \mathcal{F}} r 
    \overset{\text{\cref{lem:gen-cost}}}{\leq} \frac{2+\eps}{\eps} \cdot (\Gamma_0 + \sum_{i = 1}^{T} r^*_{i})
    &\overset{\text{\cref{lem:ratioBound}}}{\leq} \frac{2+\eps}{\eps} \cdot (\Gamma_0 + \sum_{i=1}^{|\mathcal{C}|-k} \frac{\opt^R_{\SoRbrief}}{i}) \\ 
    &= O(\frac{1}{\eps}\cdot (\Gamma_0 + \log(|\mathcal{C}| - k+1) \cdot \opt^R_{\SoRbrief})).
\end{align*}

Next, we show that the maximum cluster radius in $\mathcal{C} \cup \mathcal{F}$ is at most $R' + 2R$. By \cref{clm:CClusters}, the radius of every cluster in $\mathcal{C}$ is bounded by $R'$. Furthermore, by definition, every cluster in $\mathcal{F}$ has a radius of $R' + 2R$ and is never merged after being added to $\mathcal{F}$. Therefore, the clusters in $\mathcal{C} \cup \mathcal{F}$, as returned by Algorithm~\ref{alg:warmup}, have radii at most $(\frac{R'}{R} + 2) \cdot R = R' + 2R$.

\paragraph{Runtime analysis.}     By \cref{lem:ratioBound}, the main loop of the algorithm decreases the number of clusters by at least one per iteration and, therefore, runs for at most $|\mathcal{C}_0|-k$ iterations. Solving the greedy optimization problem at line~\ref{ln:greedy-choice} requires $O(n|\mathcal{C}_0|)$ time, as we need to check this ratio for all $n|\mathcal{C}_0|$ pairs $(i, r)$. The remaining steps in each iteration, including merging or removing clusters, can be implemented in $O(n)$. so each iteration runs in time $O(n |\mathcal{C}_0|)$. Hence, the total time complexity is $O(n|\mathcal{C}_0|^2)$. 
\end{proof}

\subsection{Improving the Runtime to $\widetilde{O}(nk + k^3)$}
\label{sec:near-linear}
The $O(n^3)$ running time of D-Greedy is due to two bottlenecks.
First, the algorithm may require $\Theta(n)$ merging iterations when each step combines only a constant number of clusters.
Second, a direct implementation performs an exhaustive search in every iteration to identify the most cost-effective merge (line~\ref{ln:greedy-choice}), adding another factor of $\Theta(n)$.

In this section, we introduce two technical ingredients that accelerate D-Greedy, leading to a total running time of $\widetilde{O}(nk+k^3)$.
Since in typical applications $k \ll n$, this yields a near-linear-time algorithm for BRSoR and, by setting $R=\infty$, for SoR as well.

Finally, note that BRSoR is closely related to metric $k$-center: a radius threshold $R$ is feasible precisely when $P$ can be covered by $k$ balls of radius $R$.
A classical result of \cite{gonzalez1985clustering} gives a $2$-approximation for metric $k$-center via farthest-first traversal in $O(nk)$ time, and achieving an approximation factor strictly smaller than $2$ is NP-hard.
In particular, this hardness implies that, in general, no algorithm can guarantee a bounded approximation for the SoR objective while enforcing a radius-violation factor strictly smaller than $2$.
Thus, our $(2+\eps)R$ radius guarantee is essentially tight.
Moreover, our $\widetilde{O}(nk+k^3)$ algorithm has essentially the same dependence on $n$ as the standard $k$-center baseline (up to polylogarithmic factors), while additionally optimizing the sum-of-radii objective under a radius bound.

\begin{algorithm}[t]
\caption{A scalable greedy algorithm for BRSoR $k$-clustering (F-Greedy).}
\label{alg:linear}
\begin{algorithmic}[1]
\State {\bfseries Input:} $R, k, \eps$
    \State{\bf initialize} $\mathcal{F} = \mathcal{C} = \emptyset$
    \For{point $i \in P$}
        \State $C_i \gets \{(i, 0)\}$, and $\mathcal{C} \gets \mathcal{C} \cup C_i$ 
    \EndFor
    \While{$|\mathcal{C}| + |\mathcal{F} | > k$}
        \State $P' = \text{centers of the clusters in } \mathcal{C}$.
        \State $k' \gets k - |\mathcal{F}|$
        \If{$|\mathcal{C}| \geq 3k$}
            \State $I \gets 6 \log n$ random samples from $P'$, $lb \gets \frac{|\mathcal{C}|}{6k'}$
        \Else
            \State $I \gets P'$, $lb \gets 1$
        \EndIf
        \State{$(i^*, r_i^*) \gets \text{arg\,min}_{i,r}  \frac{r}{n_i(r)}$} \Comment{$\forall i \in I$ and $r \leq 2 R$, where $|S_i(r)| \ge lb$, $n_i(r) \ge 1$} \label{ln:greedy-choice-linear}
        \State \Comment{$S_i(r) = \{c\in \mathcal{C} \;|\; d(c,i) \le r\}$}
        \State \Comment{$n_i(r) = \min (|S_i(r)|-1, |\mathcal{C}| + |\mathcal{F}| - k)$}
        
        \State $T_{i^*} \gets \bigcup_{j\in S_{i^*}(r_i^*)}C_j$,\; $R^*_i\gets \max_{v\in T_{i^*}}d(i^*, v)$
        \State $\mathcal{C} \gets \mathcal{C} \setminus S_{i^*}(r_i^*)$
        \If{$R_i^* > \eps R$}
            \State $\mathcal{F} \gets \mathcal{F} \cup \{F_{i^*} := (i^*, (2+\eps)R)\}$
            \State {\bf remove} any cluster completely included in $F_{i^*}$
        \Else
            \State $\mathcal{C} \gets \mathcal{C} \cup \{C_{i^*} := (i^*, R_i^*)\}$
        \EndIf
    \EndWhile
    \State \textbf{return} clusters in $\mathcal{C} \cup \mathcal{F}$
\end{algorithmic}
\end{algorithm}


\begin{enumerate}[leftmargin=*]
    \item[i.] \textbf{Fewer iterations via aggressive merges.}
    Instead of merging only a constant number of clusters per step, we merge many clusters at once so that each iteration removes a $\Theta(1/k)$ fraction of the remaining clusters.
    This reduces the number of iterations to $O(k\log n)$, while preserving the $O(\frac{\log n}{\eps})$ approximation guarantee.

    \item[ii.] \textbf{Fast greedy selection via random sampling.}
    The main per-iteration cost comes from the greedy choice $(i^*,r^*) \in \arg\min_{i,r} \frac{r}{n_i(r)}$, which naively scans all candidates.
    We show that it suffices to evaluate this objective on a uniformly random subset of $O(\log n)$ candidates.
    With high probability, this produces an approximately optimal choice and reduces the per-iteration time to $\widetilde{O}(n)$.
\end{enumerate}
Putting these ingredients together gives the following near-linear-time bicriteria approximation. The guarantees hold with high probability.\footnote{With probability at least \(1-n^{-c}\)
for some constant \(c>0\).}

\thmlinear*

 \subsubsection{Analysis of F-Greedy}

 We begin by showing how random sampling can speed up the computation in line~\ref{ln:greedy-choice} of Algorithm~\ref{alg:warmup}. Next, we prove that by forcing the algorithm to merge a large fraction of clusters in each iteration, the main loop terminates after only a few iterations. Finally, we combine these two ideas to obtain \textsc{F-Greedy}, a $\tilde{O}(nk + k^3)$ time algorithm for BRSoR and SoR clustering.

\paragraph{I. Utilizing Randomization to Solve the Greedy Optimization Problem}
We employ sampling methods to improve the runtime of our greedy algorithm. The main components for improving the runtime of the greedy algorithm is {\em sampling centers} as described below. We will note that the structural properties of $\mathcal{C}$ and $\mathcal{F}$ in \cref{sec:warmup-greedy} similarly hold for F-Greedy.

\paragraph{Sampling centers.}
One of the primary bottlenecks in the time complexity of \cref{alg:warmup} lies in the selection of $(i^*, r^*)$ at line~\ref{ln:greedy-choice}. The straightforward approach to this greedy optimization involves evaluating all $n^2$ possible clusters to identify the optimal choice. However, for the purposes of our analysis, it is not necessary to find the exact best choice of $(i^*, r^*)$. Instead, any choice that satisfies $r/n_i(r) \leq {\opt^R_{\SoRbrief}}/({|\mathcal{C}^t| + |\mathcal{F}^t| - k})$ is sufficient.

We further relax this condition by searching for an \emph{approximately cost-efficient cluster} in each iteration. Specifically, in iteration $t$ of Algorithm~\ref{alg:linear}, we say that a cluster $(i, r)$ is \emph{$\alpha$-approximate} if the following condition holds: \begin{align} \frac{r}{n_i(r)} \leq \alpha \cdot \frac{\opt^R_{\SoRbrief}}{|\mathcal{C}^t| + |\mathcal{F}^t| - k}. \end{align}
Moreover, we say that a point $i$ is an \emph{$\alpha$-approximate center} in iteration $t$ if there exists a permissible radius $r$ such that the cluster $(i, r)$ is $\alpha$-approximate 

\begin{claim}
    Any point $c$ within an $\alpha$-approximate cluster $(i, r)$ in iteration $t$ is a $2\alpha$-approximate center in the same iteration.
\end{claim}
\begin{proof}
Since $d(i, c) \leq r$, a ball of radius $r$ centered at $i$ lies completely inside the ball of radius $2r$ centered at $c$. Hence, $\frac{2r}{n_c(2r)} \leq 2\cdot \big(\frac{r}{n_i(r)}\big) \leq 2\alpha \cdot \frac{\opt^R_{\SoRbrief}}{|\mathcal{C}^t| + |\mathcal{F}^t| - k}$ which implies that $(c, 2r)$ is a $2\alpha$-approximate cluster.
\end{proof}

Next, we show that for a constant fraction of points, there exists a cluster radius that constitutes a $2$-approximate cluster in the iteration. more precisely,  

\begin{theorem} \label{thm:good-points}
    At iteration $t$ of Algorithm~\ref{alg:linear}, if $|\mathcal{C}^t| \geq 3k$, then at least $1/3$ of centers in $\mathcal{C}^t$ are $4$-approximate centers.
\end{theorem}

\begin{proof}
    Let the set $\mathcal{D}$ denote all the cluster centers of $\mathcal{C}^t$ that are not covered by a $2$-approximate cluster, and also let $\mathcal{C}^*$ denote the optimal clustering. Let $\mathcal{C}^*_1$ denote the $k_1$ centers in $\mathcal{C}^*$ that are not within distance $R$ of centers in $\mathcal{F}^t$. 
    By Claim~\ref{clm:FCdistance},
    the clusters in $\mathcal{C}^*_1$
    cover all the points in $\mathcal{D}$, therefore,
    from the proof of Lemma \ref{lem:ratioBound} we know a cluster $(i, r) \in \mathcal{C}^*$ exists that $\frac{r}{n_i(r)} \leq \frac{\opt^R_{\SoRbrief}}{|\mathcal{D}| - k_1}$. If $|\mathcal{D}| \geq \frac{2|\mathcal{C}^t|}{3}$, since $|\mathcal{C}^t| \geq 3k \geq 3k_1$, then,
    \begin{align*}
       \frac{\opt^R_{\SoRbrief}}{|\mathcal{D}| - k_1}  &\leq \frac{\opt^R_{\SoRbrief}}{(\frac{2|\mathcal{C}^t|}{3} - \frac{k_1}{2})  - \frac{k_1}{2}} && \rhd 3|\mathcal{D}| \geq 2|\mathcal{C}^t|
       \\ &\leq \frac{2\opt^R_{\SoRbrief}}{|\mathcal{C}^t| - k_1} && \rhd |\mathcal{C}^t| \geq 3k_1
        \\ &\leq \frac{2\opt^R_{\SoRbrief}}{|\mathcal{C}^t| + |\mathcal{F}^t| - k} && \rhd \text{by claim \ref{clm:FUnique}}
    \end{align*}
    Therefore, $(i, r)$ is a $2$-approximate cluster that covers some points on $\mathcal{D}$ this contradicts our assumption that the points in $\mathcal{D}$ are not covered by any  $2$-approximate clusters and hence the claim is proven.
\end{proof}

Now, in each iteration, if $|\mathcal{C}^t| \geq 3k$, the algorithm will sample $2.5c\log (n)$ points from $|\mathcal{C}^t|$ and find the cluster with the best ratio centered at them, the probability of picking no $4$-approximate center on our sampling is at most $\frac{1}{n^c}$. By applying a union bound with high probability $1- \frac{1}{n^{c-1}}$ we will sample a  $4$-approximate point in every iteration. If $|\mathcal{C}^t| < 3k$, we will brute force and check all possible clusters centered at them to find the best way of merging. This will improve the running time for solving the greedy optimization to $O(n \log n + k^2)$. Note that for a radius bound $R$, we have to scan every radius below $2R$ from the sampled center $c$ to find the desired $4$-approximate cluster.

\paragraph{II. Merging More Clusters in Each Iteration}
When solving the greedy optimization problem at line~\ref{ln:greedy-choice-linear} of Algorithm \ref{alg:linear}, we aim to pick a pair $(i, r)$ with $|S_i(r)| \geq \frac{|\mathcal{C}|}{6(k - |\mathcal{F}|)}$. We will first show that by doing so, the main loop of Algorithm  \ref{alg:linear} terminates after $O(k \log n)$ iterations.

Consider the set of clusters $\mathcal{C}^t, \mathcal{F}^t$. By Claim \ref{clm:FBound}, we always have $|\mathcal{F}_{t+1}| \leq k$. Assume that $|\mathcal{C}^t| > 12k$, otherwise, $|\mathcal{C}^t \cup \mathcal{F}^t| \leq 13k$ and after only $O(k)$ iterations, the main loop terminates. Recall that our greedy procedure merges at least two clusters in each iteration.
\begin{align*}
     |\mathcal{C}_{t+1}| \leq  |\mathcal{C}^t| \cdot \big( 1 -\frac{1}{6(k - |\mathcal{F}^t|)} \big) + 1 
       &\leq |\mathcal{C}^t| \cdot \big( 1 -\frac{1}{6k} \big) + 1  && 
        \\ &\leq |\mathcal{C}^t| \cdot \big( 1 -\frac{1}{12k} \big) && \rhd |\mathcal{C}^t| > 12k
        \\ & \leq |\mathcal{C}^t| \cdot e^{-\frac{1}{12k}} && \rhd 1-x \leq e^{-x}
    \end{align*}
Therefore, after at most $O(k \log n)$ iterations, we have $|\mathcal{C}| \leq 12k$, and the main loop terminates after at most $O(k)$ additional iterations.

We now prove the existence of suitable pairs $(i, r)$ and show that they achieve a decent ratio $\frac{r}{n_i(r)}$ to ensure the termination of Algorithm~\ref{alg:linear} and a $\frac{\log n}{\varepsilon}$ approximation guarantee.

Let $\mathcal{C}^*$ be the optimal BRSoR clustering, and let $\mathcal{C}^*_1$ denote the subset of $k_1 \leq k - |\mathcal{F}^t|$ centers in $\mathcal{C}^*$ that are at distance greater than $R$ from the center in $\mathcal{F}^t$. By Theorem~\ref{thm:good-points}, at least one-third of the centers in $\mathcal{C}^t$ are covered by a 2-approximate cluster from $\mathcal{C}^*_1$ as long as $|\mathcal{C}^t| \geq 3k$. Denote these centers by $\mathcal{D}$.

Now, consider 2-approximate clusters in $\mathcal{C}^*_1$ that each cover fewer than $\frac{|\mathcal{C}^t|}{6(k - |\mathcal{F}^t|)}$ centers from $\mathcal{C}^t$. Since $|\mathcal{C}^*_1| \leq k - |\mathcal{F}^t|$, these clusters together cover at most $\frac{|\mathcal{C}^t|}{6}$ centers in $\mathcal{D}$. Therefore, at least $\frac{|\mathcal{C}^t|}{6}$ centers in $\mathcal{D}$ must be covered by a 2-approximate cluster that covers more than $\frac{|\mathcal{C}^t|}{6(k - |\mathcal{F}^t|)}$ centers in $\mathcal{C}^t$. Consequently, by sampling $c \log n$ clusters from $\mathcal{C}$, for a large enough constant $c$, at least one such point would be sampled in each iteration with high probability which ensures the termination and the approximation ratio of F-Greedy.

Now, assume $|\mathcal{C}^t| < 3k$, here, there are no additional constraints on the size of $S_i(r)$ and therefore by Lemma \ref{lem:ratioBound}, a good choice for $(i, r)$ exists.

Recall that the clusters in \(\mathcal{C}^*_1\), including the 2-approximate clusters that cover more than 
$\frac{|\mathcal{C}^t|}{6(k - |\mathcal{F}^t|)}$
of the centers in \(\mathcal{C}^t\), all have radius bounded by $R$. Therefore, by allowing F-Greedy to search for solutions \((i, r)\) with \(r \leq 2R\) in line~\ref{ln:greedy-choice-linear}, we ensure that it finds the desired solution.

\paragraph{Runtime analysis.} The size of $|\mathcal{C}|$ is greater than $12 k$ for at most $O(k \log n)$ first iterations of the main loop of Algorithm  \ref{alg:linear}. During these iterations, solving the greedy optimization problem at line~\ref{ln:greedy-choice-linear} using random sampling, takes $O(n \log n)$ time. Additionally, computing the values of $n_i(r)$ for each sampled center $i$, we require to sort the centers in $\mathcal{C}$ according to their distance $i$, which takes $O(n \log^2 n)$ time per iteration.

In the remaining $O(k)$ iterations, checking all possible pairs $(i, r)$ for the greedy optimization takes $O(k^2)$ per iteration. Therefore, the total runtime of the algorithm is $O(nk \log^3 n + k^3)$.



\subsection{Improving the Approximation to $O(\log k)$}\label{sec:log-k} \label{sec:facility}
\label{sec:logk}
A closer look at Theorem~\ref{thm:greedy-log-generalized} reveals that instead of initializing the merging process in Theorem~\ref{thm:greedy-log-generalized} from $n$ singleton clusters (D-Greedy), the algorithm can be initialized from any feasible clustering $\mathcal{C}_0$, potentially yielding better performance and faster convergence.

Motivated by this observation, we first compute an initial clustering that uses at most $2k$ centers, has maximum radius at most $3R$, and achieves sum-of-radii cost $O(\opt^R_{\SoRbrief})$.
We then invoke our greedy merging procedure (Algorithm~\ref{alg:warmup}) to reduce the number of clusters to $k$.
This merging step increases the cost by at most an additional $O(\log k)\cdot \opt^R_{\SoRbrief}$, while ensuring that every final cluster has radius $\le 5R$.

\thmgreedylogk*

We begin by constructing such an initial clustering $\mathcal{C}_0$ with at most $2k$ clusters, maximum radius at most $3R$, and sum-of-radii cost $O(\opt^R_{\SoRbrief})$.

\paragraph{I. A better initialization.} 
We consider the facility-location variant of the problem, referred to as the {\em bounded-radius sum-of-radii facility location} (BRSoR-FL) problem. Rather than imposing a hard limit of $k$ clusters, BRSoR-FL assigns an opening cost $f_i$ to each potential facility/center $i\in P$. The goal is to open a set of facilities $\mathcal{F}$ with respective radii $\{r_i\}_{i \in \mathcal{F}}$ such that each point $p \in P$ can reach an open facility at a distance of at most $R$. The objective is to minimize the overall solution cost defined as the sum of the {\em facility opening cost} (i.e., $F \coloneqq \sum_{i \in \mathcal{F}} f_i$) and {\em the sum-of-radii cost} (i.e., $C \coloneqq \sum_{i \in \mathcal{F}} r_i$). 

The following LP formulates this problem. 
Variables $y^r_i$ denote whether a cluster of radius $r$, for $r \le R$, centered at point (i.e., facility) $i$, is opened. Note that while there are infinitely many possible variables $y^r_i$, in an optimal solution, the only possibly non-zero such variables are $y^r_i$ where $r = d(i, j)$ for some $j \in P$. Hence, without loss of generality, we can only consider those $n^2$ variables, and the LP is of polynomial size.



\begin{restatable}{equation}{SorFacilityLP}
\begin{aligned}
    \min \quad & \sum_{i \in P,\, r\le R} (r + f_i)\, y_i^r \\
    \text{s.t.}\quad
    & \sum_{\substack{i\in P,\, r\le R:\\ d(i,j)\le r}} y_i^r \ge 1
    && \forall j\in P \\
    & y_i^r \ge 0 && \forall i\in P,\, r\le R
\end{aligned}
\end{restatable}

Using a standard bi-point (Lagrangian-relaxation) rounding on the facility opening costs $\{f_i\}$, we can round an optimal solution of LP \eqref{thmt@@SorFacilityLP} to an integral feasible solution for BRSoR-FL; e.g.,~\citep{jain2001approximation}. 
The resulting solution opens a set of facilities $\mathcal{F}$ with radii $\{r_i\}_{i\in\mathcal{F}}$ of maximum value at most $3R$.  
Moreover, letting $F := \sum_{i\in\mathcal{F}} f_i$ denote the total opening cost and $C := \sum_{i\in\mathcal{F}} r_i$ denote the sum-of-radii cost, we have $C + 3F \le 3\cdot \opt^R_{\FL}$, where $\opt^R_{\FL}$ is the optimum value of LP \eqref{thmt@@SorFacilityLP}.

Next, we state the guarantee for constructing a stronger initialization for our greedy merging procedure via the radius-bounded facility location relaxation.

\begin{restatable}{lemma}{leminitial}
\label{lem:initial}
Let $R > 0$ be a radius bound. There exists an algorithm running in time $O(n^2\log k)$ that outputs a feasible clustering with at most $2k$ clusters, maximum radius at most $3R$, and sum-of-radii cost at most $9\opt^R_{\SoRbrief}$.
\end{restatable}

The proof of \cref{lem:initial} appears in Appendix~\ref{app:proof-sec-logk}.

\paragraph{II. Analyzing greedy with the new initial instance.} We now initialize our greedy merging procedure with the clustering output by Lemma~\ref{lem:initial}. 
This yields an $O(\log k)$ approximation while preserving a constant-factor radius bound.

\begin{proof}[Proof of Theorem~\ref{thm:greedy-improved-approx}]
By Lemma~\ref{lem:initial}, we can compute a clustering $\mathcal{C}_0$ with $\le 2k$ clusters, maximum radius $\le 3R$, whose SoR cost is  $\le 9\opt^R_{\SoRbrief}$.
Setting $\eps=1$ in Theorem~\ref{thm:greedy-log-generalized} and initializing the greedy procedure from $\mathcal{C}_0$ completes the proof.
Its runtime is $O(n^2\log k + nk^2)$.
\end{proof}

%% file: Sections/Experiments.tex
\section{Experiments}
\label{sec:experiments}
In this section, we evaluate F-Greedy for BRSoR on three UCI datasets listed below, focusing on cost, radius-violation, and running time. We use the Euclidean metric throughout. 
For BRSoR, we set $R$ to several multiples of the approximate $k$-center radius returned by the standard farthest-first $k$-center algorithm~\citep{gonzalez1985clustering}. 
For randomized methods, we run 20 independent trials and report averages.

We consider the following datasets in our experiments. 

\smallskip

\begin{itemize}
    \item \textbf{Census.} Records from the 1990 US Census.\footnote{\url{https://tinyurl.com/UScensus90}}
We use a $25$-dimensional numerical representation to test scalability on large, high-dimensional data.

\item  \textbf{Diabetes.} Ten years of clinical records from 130 US hospitals~\citep{Strack2014ImpactOH}.\footnote{\url{https://tinyurl.com/diabetes130}}
We represent each record in $\mathbb{R}^5$ using {\em age}, {\em time-in-hospital}, {\em num-lab-procedures}, {\em num-procedures}, and {\em num-medications}.

\item \textbf{Adult.} Records from the 1994 Census database~\citep{Kohavi1996ScalingNaive-Bayes}.\footnote{\url{https://tinyurl.com/adult-1996}}
We represent each record in $\mathbb{R}^4$ using {\em age}, {\em education-num}, {\em capital-gain}, and {\em hours-per-week}.
\end{itemize}

\begin{table}[t]
    \centering
    \begingroup
    \fontsize{9}{11}\selectfont
    \rmfamily
    \begin{tabular}{lcc}
        \toprule
        \textbf{Dataset}
        & \textbf{Dimension}
        & \textbf{Number of points} \\
        \midrule
        Census   & 25 & 1,234,582 \\
        Diabetes &  5 &   101,766 \\
        Adult    &  4 &    32,332 \\
        \bottomrule
    \end{tabular}
    \endgroup
    \caption{The three datasets used in our empirical evaluation.}
    \label{tab:datasets}
\end{table}

Appendix~\ref{app:more-exp} includes additional datasets: three further Euclidean datasets and the p-median dataset, which contains instances over general metrics induced by weighted graphs. Across all of them, we observe the same consistent trend: F-Greedy interpolates between Sum-of-Radii and 
$k$-center clusterings. The selected datasets
are standard benchmarks for the empirical evaluation of clustering
algorithms.

\paragraph{Methods and baselines.}
We implemented the greedy and LP-based algorithms of~\citep{charikar2001clustering} (\textbf{CP-Greedy} and \textbf{CP-LP}), as well as our scalable Algorithm~\ref{alg:linear} (\textbf{F-Greedy}).
To assess violations of the radius bound, we compare the maximum cluster radius of each method to the $k$-center value returned by the greedy algorithm of~\citep{gonzalez1985clustering}; throughout, we denote this value by $\delta_k$. The radius bound
    $R$ is set to multiples of $\delta_k$.
To evaluate sum-of-radii performance, we use an LP solver to compute the value of a linear programming relaxation for SoR clustering, LP \eqref{lp:BRSoR-LP}, which provides a lower bound on the optimal SoR cost (rather than the exact optimum) using Gurobi LP solver \cite{gurobi}.  

\begin{equation}
    \label{lp:BRSoR-LP}
    \begin{aligned}
    \min \quad & \sum_{i \in P,\, r\le R} r\, y_i^r \\
    \text{s.t.}\quad 
    & \sum_{\substack{i\in P,\, r\le R:\\ d(i,j)\le r}} y_i^r \ge 1
    &&\forall j\in P \\
    & \sum_{i\in P,\, r\le R} y_i^r \le k \\
    & y_i^r \ge 0 && \forall i\in P,\, r\le R 
\end{aligned}
\end{equation}

All methods were implemented in Python~3.13.5 and run on a MacBook Pro (Apple M1 Pro, 16\,GB RAM).

\medskip

\paragraph{Results.} We report the following key observations: 

\begin{figure}[!htp]
    \centering
    \begin{subfigure}[b]{0.31\textwidth}
        \centering
        \includegraphics[width=\linewidth]{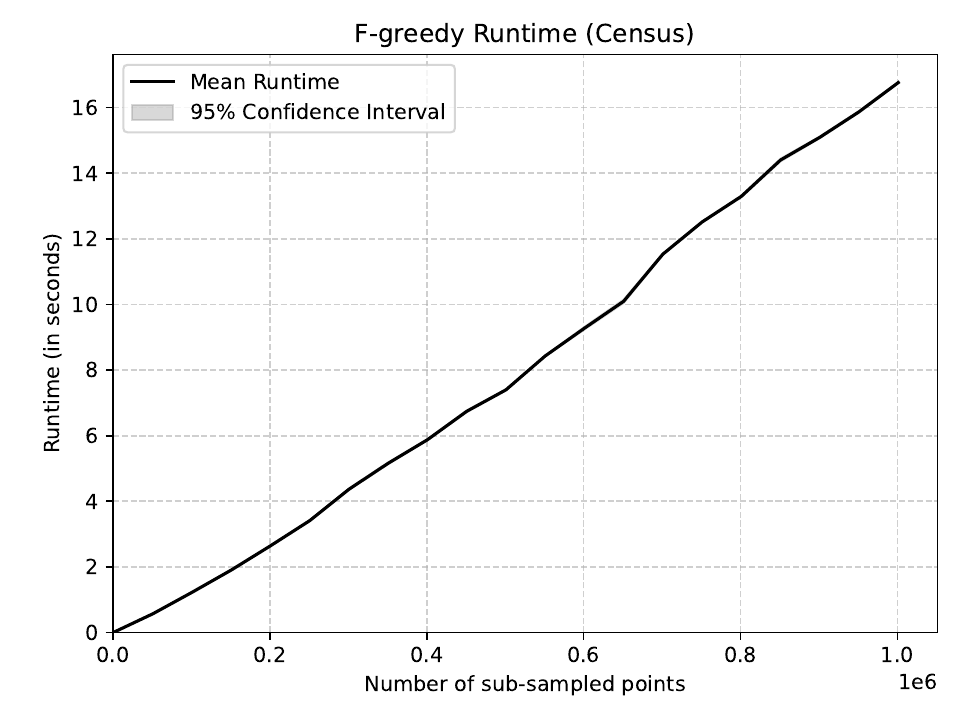}
    \end{subfigure}
    \hfill
    \begin{subfigure}[b]{0.31\textwidth}
        \centering
        \includegraphics[width=\linewidth]{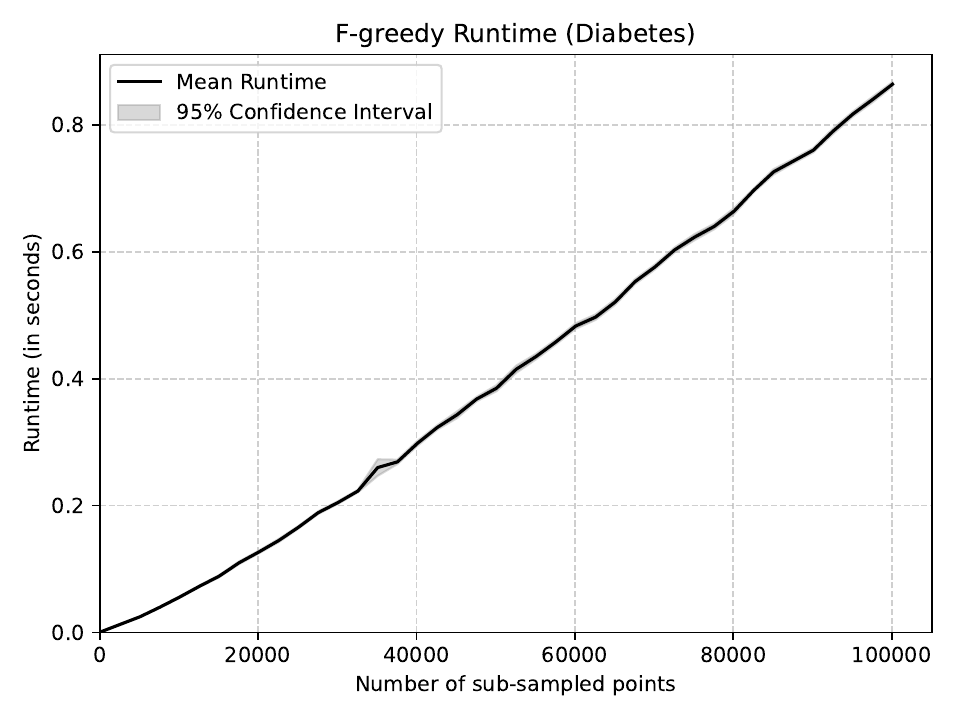}
    \end{subfigure}
    \hfill
    \begin{subfigure}[b]{0.31\textwidth}
        \centering
        \includegraphics[width=\linewidth]{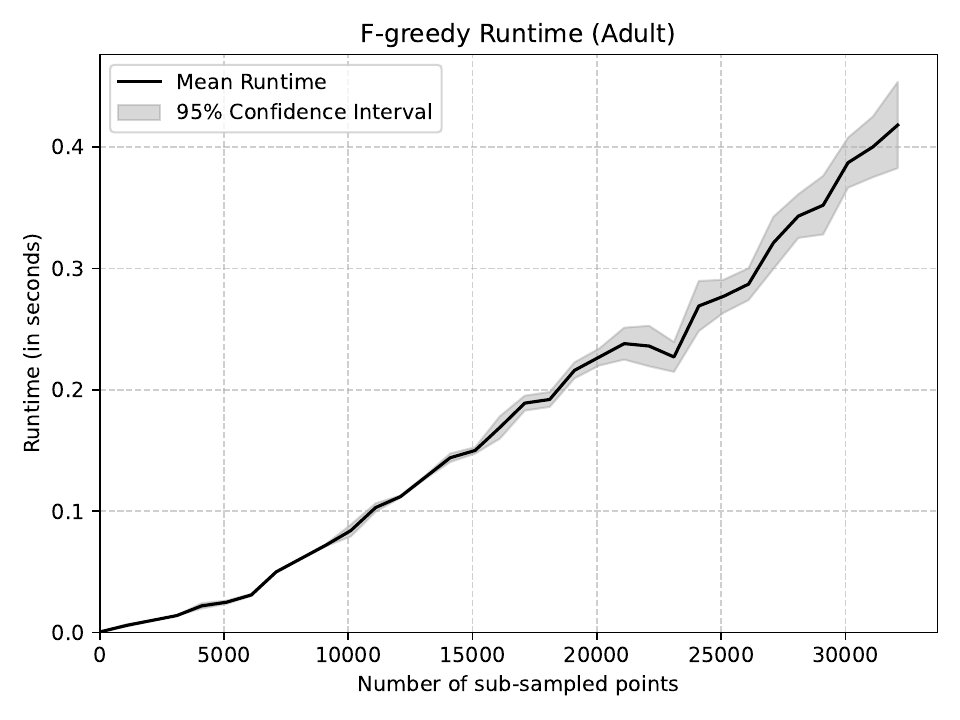}
    \end{subfigure}
    \caption{The runtime of F-Greedy for different number of sub-sampled points in census, diabetes, and adult datasets ($k = 25$).}
    \label{fig:f_greedy_runtime}
    \label{fig:combined}
\end{figure}

\noindent\textbf{I.} Figure~\ref{fig:f_greedy_runtime} reports F-Greedy's running time on Census, Diabetes, and Adult as the subsample size grows. On all, runtime scales roughly linearly and stays practical past one million points, with tight confidence intervals across randomized runs.

\begin{table}[!htp]
    \centering
    \begingroup
    \fontsize{8.5}{10}\selectfont
    \rmfamily
    \setlength{\tabcolsep}{0.8mm}
    \begin{tabular}{@{}ccccc@{}}
        \toprule
        \textbf{Algorithm}
        & \textbf{Points}
        & \textbf{SoR}
        & \textbf{$k$-center}
        & \textbf{Time (s)} \\
        \midrule
        F-Greedy ($R = 1.353$) & All    &  71.508 &  2.965 &   2.164 \\
        F-Greedy ($R = 2.030$) & All    &  19.67 &  4.506 &   1.034 \\
        F-Greedy ($R = 2.707$) & All    &  9.545 &  5.427 &   0.958 \\
        Greedy $k$-center      & All    & 125.244 & 2.707 &   0.117 \\
        CP-Greedy              & 15,000 &  10.337 & 10.337 &  30.921 \\
        CP-LP                  & 1,000  &   9.951 &  9.951 & 145.554 \\
        \bottomrule
    \end{tabular}
    \endgroup
    \caption{Comparison of SoR cost, $k$-center cost, and running
    time on the Diabetes dataset with $k=50$.}
    \label{tab:compare-methods-diabetes}
\end{table}

\begin{table}[!htp]
    \centering
    \begingroup
    \fontsize{8.5}{10}\selectfont
    \rmfamily
    \setlength{\tabcolsep}{0.8mm}
    \begin{tabular}{@{}ccccc@{}}
        \toprule
        \textbf{Algorithm}
        & \textbf{Points}
        & \textbf{SoR}
        & \textbf{$k$-center}
        & \textbf{Time (s)} \\
        \midrule
        F-Greedy ($R = 4.349$) & All    & 181.477 &  8.816 &  32.74 \\
        F-Greedy ($R = 6.524$) & All    &  23.364 & 13.047 &  23.144 \\
        Greedy $k$-center      & All    & 417.692 &  8.698 &   5.258 \\
        CP-Greedy              & 15,000 &  32.540 & 26.653 &  33.112 \\
        CP-LP                  & 1,000  &  23.979 & 23.979 & 157.084 \\
        \bottomrule
    \end{tabular}
    \endgroup
    \caption{Comparison of SoR cost, $k$-center cost, and running
    time on the Census dataset with $k=50$.}
    \label{tab:compare-methods-census}
\end{table}

\begin{table}[!htp]
    \centering
    \begingroup
    \fontsize{8.5}{10}\selectfont
    \rmfamily
    \setlength{\tabcolsep}{0.8mm}
    \begin{tabular}{@{}ccccc@{}}
        \toprule
        \textbf{Algorithm}
        & \textbf{Points}
        & \textbf{SoR}
        & \textbf{$k$-center}
        & \textbf{Time (s)} \\
        \midrule
        F-Greedy ($R = 0.864$) & All   & 36.804 & 2.11  &   0.23  \\
        F-Greedy ($R = 1.296$) & All   & 17.676 & 2.685 &   0.114 \\
        F-Greedy ($R = 1.728$) & All   &  9.001 & 3.569 &   0.067 \\
        Greedy $k$-center      & All   & 68.217 & 1.728 &   0.067 \\
        CP-Greedy              & All   & 10.378 & 8.672 &  17.192 \\
        CP-LP                  & 1,000 &  9.036 & 9.036 & 279.472 \\
        \bottomrule
    \end{tabular}
    \endgroup
    \caption{Comparison of SoR cost, $k$-center cost, and running
    time on the Adult dataset with $k=50$.}
    \label{tab:compare-methods-adult}
\end{table}

\noindent\textbf{II.} Tables~\ref{tab:compare-methods-diabetes}, \ref{tab:compare-methods-census}, and~\ref{tab:compare-methods-adult} compare F-Greedy against CP-Greedy, CP-LP, and a greedy $k$-center baseline on Diabetes, Census, and Adult.
Since CP-Greedy and CP-LP are far more expensive, we run them on much smaller subsamples and F-Greedy on the full datasets.
Three takeaways emerge.
(1) The unbounded SoR methods (CP-Greedy, CP-LP) often return similar SoR and $k$-center values, consistent with one dominant cluster and reflecting the incompatibility of Theorems~\ref{thm:conflicting-objectives} and~\ref{thm:conflicting-objectives-euclidean}.
(2) F-Greedy makes the trade-off explicit: tightening $R$ lowers the maximum radius but raises SoR cost, and relaxing $R$ does the reverse (Table~\ref{tab:compare-methods-diabetes}).
(3) Even on the full datasets, F-Greedy is consistently faster than CP-Greedy and CP-LP on their smaller subsamples.

\begin{figure}[h]
  \centering
  \includegraphics[width=0.86\columnwidth]{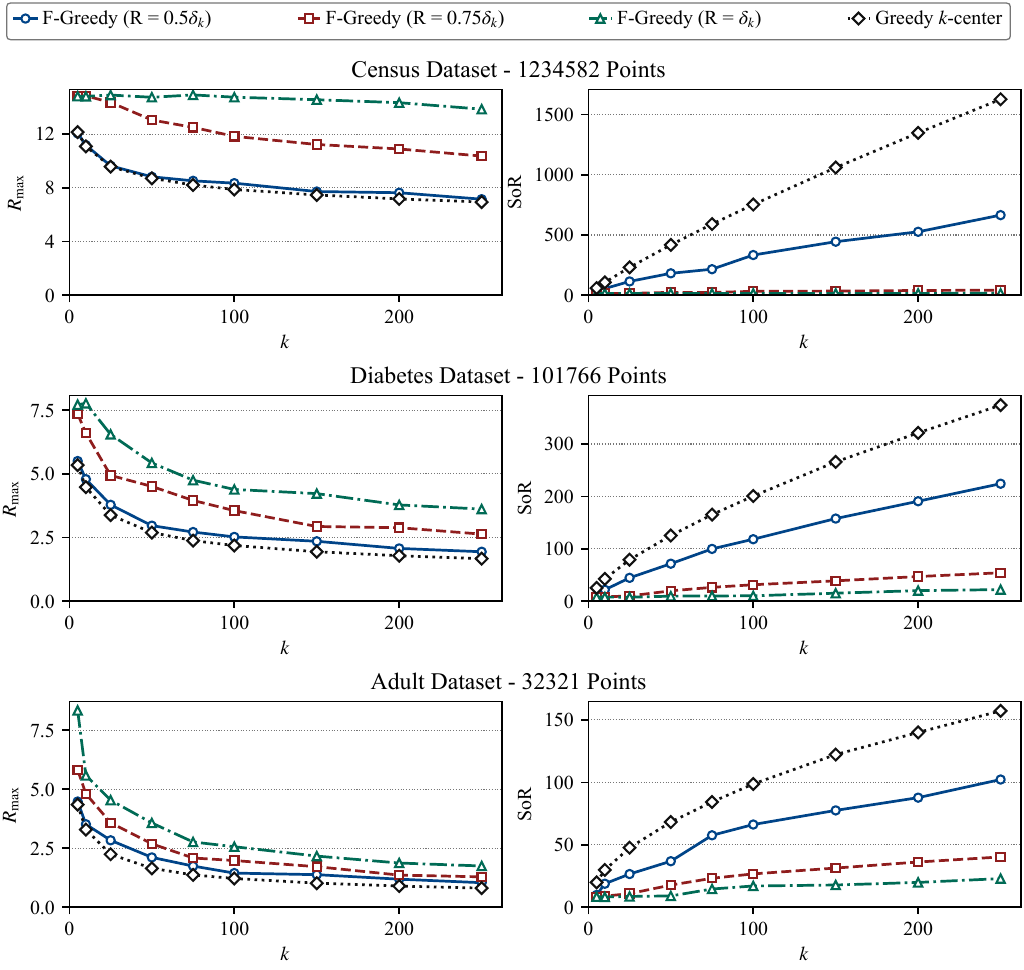}
\caption{Comparison of the SoR and $k$-center values for F-Greedy and greedy $k$-center on the Census, Diabetes, and Adult datasets for various values of $k$. Here, $R_{\max}$ denotes the largest radius of the clustering.}
\label{fig:f_greedy_compare_census_diabetes_adult}
\end{figure}

\noindent\textbf{III.} Figure~\ref{fig:f_greedy_compare_census_diabetes_adult} show F-Greedy on Census, Diabetes, and Adult as $k$ varies, with $R$ set to multiples of $\delta_k$.
Each reports F-Greedy's $k$-center cost (maximum radius) and SoR cost across choices of $R$, alongside the $k$-center baseline.
On all three, tightening $R$ raises SoR cost smoothly and predictably; F-Greedy typically attains a maximum radius only slightly above the $k$-center value while achieving substantially smaller SoR cost.
These results show that BRSoR interpolates between the $k$-center and SoR objectives in a flexible, controllable way.

\begin{table}[!h]
    \centering
    \begingroup
    \fontsize{9}{11}\selectfont
    \rmfamily
    \begin{tabular}{@{}cccc@{}}
        \toprule
        \textbf{Dataset}
        & \textbf{Subsampled}
        & \textbf{F-Greedy}
        & \textbf{LP value} \\
        \midrule
        Census   & No   & 35.945 & --    \\
        Census   &  Yes (1,000 points) & 13.344 & 8.966 \\
        Diabetes & No   & 14.221 & --    \\
        Diabetes & Yes (1,000 points) &  6.983 & 3.956 \\
        Adult    & No   & 10.91  & --    \\
        Adult    & Yes (1,000 points) &  6.358 & 3.396 \\
        \bottomrule
    \end{tabular}
    \endgroup
    \caption{Comparison of F-Greedy SoR objectives with LP
    lower bounds on Census, Diabetes, and Adult for $k=25$.}
    \label{tab:sor-comparison}
\end{table}

\noindent\textbf{IV.} Table \ref{tab:sor-comparison} compares the SoR objective achieved by (unbounded) F-Greedy against LP lower bounds computed on subsampled instances. Note that the LP formulation of SoR clustering has quadratically many variables in the number of points. Across all datasets, F-Greedy remains within a small constant factor of the LP lower bound, even though the latter is computed on significantly smaller instances. This suggests that the logarithmic approximation guarantees are conservative in practice.

%% file: Sections/Appendix/MoreExperiments.tex
\section{More Experiments}
\label{app:more-exp}

\subsection{Experiments on the p-median Dataset}

We further evaluate the performance of F-Greedy on metric spaces induced by weighted graphs, using instances from the p-median dataset \citep{Beasley1990ORLibraryDT}. For these instances, the corresponding value of $k$ and its optimal $k$-center value are known; we denote it by $\delta^*$ and set the radius bound to fixed multiples of $\delta^*$. 

Table~\ref{tab:p-median-1} compares the sum-of-radii cost achieved by F-Greedy with an LP lower bound on the optimal sum-of-radii value. 
 F-Greedy attains a small constant-factor gap relative to the LP lower bound while respecting the prescribed radius bound.

\begin{table}[h]
    \centering
    \resizebox{0.86\linewidth}{!}{%
    \begin{tabular}{ccccc}
        \toprule
         \textbf{Instance} & \textbf{F-Greedy SoR} &  \textbf{LP lower bound} & \textbf{F-Greedy Largest cluster} & \textbf{Radius Bound} \\
        \midrule
        pmed4 &   284.36   &    191.538   &     147.54 & 148   \\
        pmed10 &   128.0   &    97.636   &     40.0 & 40.0   \\
        pmed15 &   95.0   &    68.429   &     36.0 & 36.0   \\
         pmed19 &   128.94   &    66.526   &     36.12 & 36.0   \\
         pmed20 &   191.52   &    150.518   &  26.5 &  26.0    \\

        \bottomrule
    \end{tabular}
    }
    \caption{Comparison of F-Greedy against LP lower bounds on p-median instances, which induce shortest-path metrics on weighted graphs. The radius bound is set to fixed multiples of the optimal $k$-center value $\delta^*$ for each instance. F-Greedy achieves a small constant-factor gap relative to the LP lower bound while tightly respecting the prescribed radius bound.}
    \label{tab:p-median-1}
\end{table}

\subsection{Experiments on Additional Euclidean Datasets}
In this section, we report the performance of our algorithm on three further Euclidean datasets. 

\begin{itemize}
    \item \textbf{Bank Marketing.}
    Records of $4521$ clients from telephone-based direct-marketing campaigns
    conducted by a Portuguese banking institution.\footnote{\url{https://doi.org/10.24432/C5K306}}

    \item \textbf{Drug Consumption.}
    Records for \(1885\) respondents represented by quantified demographic and personality attribute in $\mathbb{R}^4$.\footnote{\url{https://doi.org/10.24432/C5TC7S}}

    \item \textbf{Indian Liver Patient Dataset (ILPD).}
    Clinical records collected in Andhra Pradesh, India.\footnote{\url{https://doi.org/10.24432/C5D02C}}
\end{itemize}

\begin{table}[ht]
    \centering
    \resizebox{0.65\linewidth}{!}{%
    \begin{tabular}{cccc}
        \toprule
        \textbf{Algorithm} & \textbf{sum-of-radii} & \textbf{$k$-center} & \textbf{runtime (sec)} \\
        \midrule
        F-Greedy ($R = 1.043$) &   22.056   &     2.444   &     0.047   \\
        F-Greedy ($R = 1.564$) &  12.920    &    3.245  &    0.043   \\

        Greedy $k$-center            &   36.099   &     2.085   &     0.002    \\
        CP-Greedy  &   10.464   &    7.846   &   12.017    \\
        CP-LP (sub-sampled $1000$ points)      &   11.161 &    11.161   &   131.186    \\
        \bottomrule
    \end{tabular}
    }
    \caption{Comparison of SoR and $k$-center objectives, and runtime of F-Greedy with Greedy $k$-center, CP-Greedy, and CP-LP, across bank marketing dataset for $k = 25$. The values selected for radius bound $R$ are multiples of $k$-center value.}
    \label{tab:compare-methods-bank}
\end{table}

\begin{table}[ht]
    \centering
    \resizebox{0.7\linewidth}{!}{%
    \begin{tabular}{cccc}
        \toprule
        \textbf{Algorithm} & \textbf{sum-of-radii} & \textbf{$k$-center} & \textbf{runtime (sec)} \\
        \midrule
        F-Greedy ($R = 2.122$) &   29.799   &     4.288   &    0.015   \\
        Greedy $k$-center            &   97.495   &    4.244   &     0.002    \\
        CP-Greedy  &   8.933   &    8.933   &   0.358    \\
        CP-LP (sub-sampled $1000$ points)      &   13.323 &    13.323   &   101.216    \\
        \bottomrule
    \end{tabular}
    }
    \caption{Comparison of SoR and $k$-center objectives, and runtime of F-Greedy with Greedy $k$-center, CP-Greedy, and CP-LP, across drug consumption dataset for $k = 25$. The values selected for radius bound $R$ are multiples of $k$-center value.}
    \label{tab:compare-methods-drug}
\end{table}

\begin{table}[!ht]
    \centering
    \resizebox{0.7\linewidth}{!}{%
    \begin{tabular}{cccc}
        \toprule
        \textbf{Algorithm} & \textbf{sum-of-radii} & \textbf{$k$-center} & \textbf{runtime (sec)} \\
        \midrule
        F-Greedy ($R = 1.806$) &   31.565   &     3.734  &    0.012   \\
        F-Greedy ($R = 2.709$) &   10.239   &     5.353   &    0.004   \\
        Greedy $k$-center            &   59.265   &     3.612   &     0.001    \\
        CP-Greedy  &   13.043  &    13.043   &   0.149    \\
        CP-LP     &   16.06 &    16.06   &   44.093   \\
        \bottomrule
    \end{tabular}
    }
    \caption{Comparison of SoR and $k$-center objectives, and runtime of F-Greedy with Greedy $k$-center, CP-Greedy, and CP-LP, across Indian liver patients dataset for $k = 25$. The values selected for radius bound $R$ are multiples of $k$-center value.}
    \label{tab:compare-methods-ILPD}
\end{table}

\begin{figure}[!ht]
  \centering
 \includegraphics[width=0.8\textwidth]{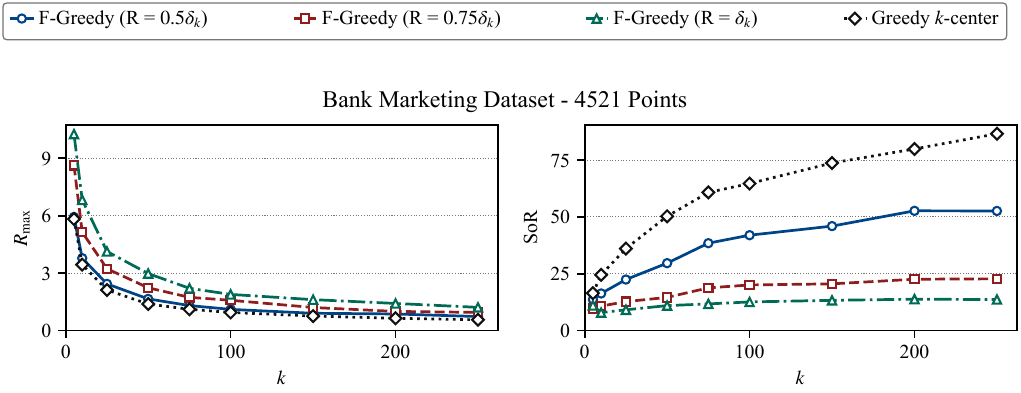}
\caption{Comparison of the SoR and $k$-center values for F-Greedy and greedy $k$-center on bank marketing dataset.}
    \label{fig:f_greedy_compare_bank}
\end{figure}

\begin{figure}[!ht]
  \centering
  \includegraphics[width=0.8\textwidth]{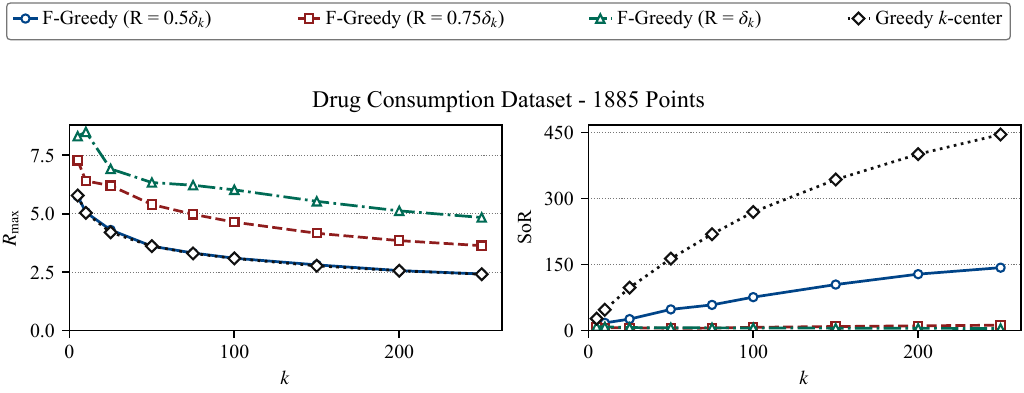}
\caption{Comparison of the SoR and $k$-center values for F-Greedy and greedy $k$-center on drug consumption dataset.}
    \label{fig:f_greedy_compare_drug}
\end{figure}

\begin{figure}[!ht]
  \centering
  \includegraphics[width=0.8\textwidth]{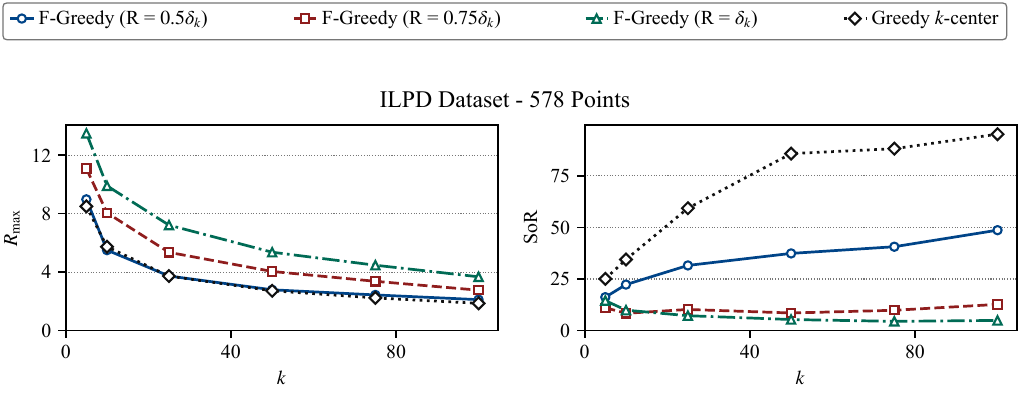}
\caption{Comparison of the SoR and $k$-center values for F-Greedy and greedy $k$-center on Indian liver patients dataset.}
    \label{fig:f_greedy_compare_ILPD}
\end{figure}

Additionally, in Table \ref{tab:stability} we report the mean and standard deviation of F-Greedy's largest cluster and sum-of-radii objectives on Census, Diabetes, and Adult datasets. The results exhibit low variability across runs. 
\begin{table}[!h]
    \centering
    {\fontsize{9}{11}\selectfont
    \begin{tabular}{lcccc}
        \toprule
        \textbf{Instance} & \textbf{Sum-of-Radii} & \textbf{Sum-of-Radii SD} & \textbf{$k$-center} & \textbf{$k$-center SD} \\
        \midrule
        Census & 313.215 & 12.851 & 8.187 & 0.664 \\
        Diabetes & 111.484 & 2.934 & 2.535 & 0.345 \\
        Adult & 100.976 & 3.109 & 2.717 & 0.297 \\
        \bottomrule
    \end{tabular}
    \caption{Mean performance and standard deviation of F-Greedy ($k=100$) on the Census, Diabetes, and Adult datasets. The radius bound is set to $0.5\delta_k$.}
    \label{tab:stability}
    }
\end{table}

%% file: Sections/Appendix/TightEuclidean.tex
\section{Tightness of Inconsistency Results}
\label{app:tightness-both}
\subsection{Tightness of \cref{thm:conflict}}
\label{app:conflict}

In this section, we present a simple algorithm that achieves matching simultaneous approximation bounds with \cref{thm:conflict}. Concretely, we show given a value $1\leq \alpha = O(k)$, there exists a $k$-clustering which is an $O(\alpha)$ approximation for the $k$-center clustering and a $O\left(k/\alpha\right)$ approximation for sum-of-radii clustering.

\begin{theorem} \label{thm:general-tight}
    For any $1\leq\alpha = O(k)$, there exists a polynomial-time algorithm that opens at most $k$ clusters and achieves an $\left(O(\alpha), O\left(k/\alpha\right)\right)$-simultaneous approximation for the $k$-center and sum-of-radii objectives.
\end{theorem}

\begin{proof}
    Let $\mathcal{C}_{\SoRbrief}$ be an $O(1)$ approximation $\SoR$ clustering  and $\mathcal{C}_{\kC}$ be an $O(1)$ approximation $\kcenter$ clustering. Such clustering are obtainable in polynomial time. Let $\Delta_{\SoRbrief}$ and $\Delta_{\kcenter}$ respectively denote the largest cluster used in $\mathcal{C}_{\SoRbrief}$ and $\mathcal{C}_{\kcenter}$. Similarly, let $\Gamma_{\SoRbrief}$ and $\Gamma_{\kcenter}$ respectively denote the sum-of-radii of the clusters in $\mathcal{C}_{\SoRbrief}$ and $\mathcal{C}_{\kcenter}$. The algorithm acts differently depending on two cases,
\begin{itemize}
    \item \textbf{Case 1: $\Delta_{\SoRbrief} \leq \alpha \cdot \Delta_{\kcenter}.$} In this case, the algorithm returns $\mathcal{C}_{\SoRbrief}$. Since $\Delta_{\SoRbrief} \leq \alpha \cdot \Delta_{\kcenter}$ and $\mathcal{C}_{\kcenter}$ was a constant approximation algorithm for $k$-center clustering, $\mathcal{\SoRbrief}$ is an $O(\alpha)$ approximation for $k$-center clustering. Moreover, by definition, $\mathcal{\SoRbrief}$ is an $O(1)$ approximation for sum-of-radii clustering. Since $\alpha = O(k)$, $\mathcal{\SoRbrief}$ is a $O\left(k/\alpha\right)$ approximation for sum-of-radii clustering. Thus, $\mathcal{C}_\SoRbrief$ is an $\left( O(\alpha), O\left(k/\alpha\right) \right)$ simultaneous approximation for $k$-center and sum-of-radii.

    \item \textbf{Case 2: $\Delta_{\SoRbrief} > \alpha \cdot \Delta_{\kcenter}.$} In this case, the algorithm returns $\mathcal{C}_{\kcenter}$.
    Since $\mathcal{C}_{\SoRbrief}$ contains a cluster of radius $\Delta_{\SoRbrief}$, we deduce, $\Gamma_{\SoRbrief} \geq \Delta_{\SoRbrief} > \alpha \cdot \Delta_{\kcenter}$. On the other hand, since $\mathcal{C}_\kcenter$ is a $k$-clustering with maximum radius $\Delta_{\kcenter}$, we have, $\Gamma_{\kcenter} \leq k \cdot \Delta_{\kcenter}$. Therefore, the sum-of-radii cost of $\mathcal{C}_{\kcenter}$ is at most $k/\alpha$ times the sum-of-radii cost of $\mathcal{C}_{\SoRbrief}$. Since $\mathcal{C}_{\SoRbrief}$ is a constant factor approximation for sum-of-radii clustering, $\mathcal{C}_{\kcenter}$ is a $O\left( k/\alpha \right)$ approximation for sum-of-radii clustering. Moreover, this clustering is by definition a $O(1)$ approximation for $k$-center clustering. Thus, $\mathcal{C}_\kcenter$ is an $\left( O(\alpha), O\left(k/\alpha\right) \right)$ simultaneous approximation for $k$-center and sum-of-radii.
\end{itemize}
\end{proof}

\subsection{Tightness of \cref{thm:conflicting-objectives-euclidean}}

In this section, we present an algorithm that achieves a tight simultaneous approximation for the $k$-center and sum-of-radii objectives in $d$-dimensional Euclidean space, matching the bound of Theorem~\ref{thm:conflict-euclidean}. Our approach combines two constant-factor approximations for $k$-center and sum-of-radii into a single $k$-clustering that satisfies the desired simultaneous approximation. This algorithm is not intended as a practical clustering
procedure. Its sole goal is to show tightness of the inconsistency result of \cref{thm:conflicting-objectives-euclidean}.

\begin{theorem} \label{thm:Euclidean-tight}
    In a $d$-dimensional Euclidean space, for every fixed $d$, there exists a polynomial-time algorithm that opens at most $k$ clusters and achieves an $(O(1), O(k^{1-\frac{1}{d}}))$-simultaneous approximation for the $k$-center and sum-of-radii objectives.
\end{theorem}

Let $\mathcal{C}_{\kC}$ and $\mathcal{C}_{\SoRbrief}$ denote $O(1)$-approximation for $k$-center and sum-of-radii clustering, respectively. Let the $\kcenter$ cost of $\mathcal{C}_{\kC}$ be $\Delta$. The problematic clusters in $\mathcal{C}_{\SoRbrief}$ are those with radii larger than $\Delta$. Denote these clusters by $\mathcal{B}$ and the remaining clusters by $\mathcal{S}$. Similarly, let $\mathcal{B}'$ represent all clusters in $\mathcal{C}_{\kC}$ that intersect with clusters in $\mathcal{B}$, and denote the rest by $\mathcal{S}'$. Note that if $\mathcal{B} = \emptyset$, we can simply return $\mathcal{C}_{\SoRbrief}$ as the desired clustering. Similarly, if $\Delta = 0$, we can return $\mathcal{C}_{\kC}$ as the desired clustering. Therefore, we assume $\mathcal{B} \neq \emptyset$ and $\Delta > 0$ in the remainder of this section.

Our algorithm constructs two sets of clusters, $\mathcal{C}_1$ to handle the points covered by $\mathcal{B}'$ and $\mathcal{C}_2$ to handle the points covered by $\mathcal{S}$.

Consider an arbitrary ordering of the points covered by clusters in $\mathcal{B}'$. For each point $p$, if it is not yet covered in $\mathcal{C}_1$, add the cluster $(p, 2\Delta)$ to $\mathcal{C}_1$. After processing all such points, set the radius of every cluster in $\mathcal{C}_1$ to $3\Delta$. Remove any cluster in $\mathcal{S}$ that is entirely included in a cluster in $\mathcal{C}_1$.

At this stage, $\mathcal{S} \cup \mathcal{C}_1$ forms a valid clustering but may have more than $k$ clusters. To reduce the number of clusters, we apply a procedure similar to our greedy method. For each cluster $S' \in \mathcal{S}'$, remove all clusters in $\mathcal{S}$ whose centers are within $S'$ and merge these clusters into a single large cluster centered at the center of $S'$. Then, add the resulting cluster to $\mathcal{C}_2$ and Repeat this process until the total number of clusters in $\mathcal{S} \cup \mathcal{C}_1 \cup \mathcal{C}_2$ is at most $k$. Our algorithm returns the clustering $\mathcal{S} \cup \mathcal{C}_1 \cup \mathcal{C}_2$.

\begin{algorithm}[tb]
\caption{A tight algorithm to simultaneously optimize $\SoRbrief$ and $\kcenter$.}\label{alg:tight-euclidean}
\begin{algorithmic}[1]
    \State {\bf Initialize} $\mathcal{C}_1, \mathcal{C}_2 = \emptyset$
    \State $\mathcal{C}_{\SoRbrief}$ = $O(1)$ approximation $\SoR$ clustering
    \State $\mathcal{C}_{\kC}$ = $O(1)$ approximation $\kcenter$ clustering
    \State Set $\Delta, \mathcal{B}, \mathcal{B}', \mathcal{S}, \mathcal{S}'$ as defined above
    \State {$\#$ Covering the points covered by $\mathcal{B}$.}
    \For{$p$ covered in $\mathcal{B}'$}
        \If{$p$ is not covered by $\mathcal{C}_1$} 
            \State $\mathcal{C}_1 \leftarrow \mathcal{C}_1 \cup (p, 2\Delta)$
        \EndIf
    \EndFor
    \State Set the radius of any cluster in $\mathcal{C}_1$ to $3\Delta$
    \State {\bf remove} every cluster in $\mathcal{S}$ included inside $\mathcal{C}_1$
    \State {$\#$ Covering the points covered by $\mathcal{S}$.} 
    \While{$|\mathcal{C}_1 \cup \mathcal{C}_2 \cup \mathcal{S}| > k$}
    \State Let $(i, r)$ be an arbitrary cluster in $\mathcal{S}'$ with $|S_i(r)| \geq 2$  \Comment{$S_i(r) = \{(c, r_c)\in \mathcal{S} \;|\; d(c,i) \le r\}$}
    \State $\mathcal{S}' \leftarrow \mathcal{S}' \setminus (i, r)$
    \State $T_{i} \leftarrow \bigcup_{C\in S_{i}(r)}C$, and $r^*\leftarrow \max_{v\in T_{i}}d(i, v)$ 
    \State $\mathcal{S} \leftarrow \mathcal{S} \setminus S_{i}(r)$ 
    \State $\mathcal{C}_2 \leftarrow \mathcal{C}_2 \cup \{C_{i} := (i, r^*)\}$
    \EndWhile
    \State \textbf{return} clusters in $\mathcal{C}_1 \cup \mathcal{C}_2 \cup \mathcal{S}$
\end{algorithmic}
\end{algorithm}

\begin{claim} \label{clm:euclidean-kcenter-bound}
    The $\kcenter$ objective for the clustering returned by Algorithm \ref{alg:tight-euclidean} is at most $3\Delta$.
\end{claim}
\begin{proof}
    The algorithm returns the clustering $\mathcal{C}_1 \cup \mathcal{C}_2 \cup \mathcal{S}$. Every cluster in $\mathcal{S}$ by definition has a radius less than $\Delta$ and every cluster in $\mathcal{C}_1$ has radius $3\Delta$. Finally, consider a cluster in $\mathcal{C}_2$. This is the result of merging the clusters in $\mathcal{S}$ whose center is in a cluster $(i,r) \in \mathcal{S}'$, therefore, the radius of this final cluster is bounded by $r + \max_{(c', r') \in S_i(r)} r' \leq 2\Delta$. The inequality follows from the fact that $\mathcal{S}'$ is a subset of the $\mathcal{C}_{\kC}$ and therefore $r \leq \Delta$.
\end{proof}

\begin{claim} \label{clm:bound-size-C1}
    The set of clusters $\mathcal{C}_1$ found by Algorithm \ref{alg:tight-euclidean} satisfies $|\mathcal{C}_1| \leq |\mathcal{B}'|$.
\end{claim}
\begin{proof}
    For any cluster $(i, r)$ in $\mathcal{C}_1$. Let $B \in \mathcal{B}'$ be a cluster in $\mathcal{B}'$ that covers $i$ and assign $B$ to $(i, r)$. The clustering $(i, 2\Delta)$ completely contains $B$ inside. From now on, every point inside $B$ is covered by $\mathcal{C}_1$ and hence no other clustering in $\mathcal{C}_1$ is assigned to $B$. This gives one to one mapping from  $\mathcal{C}_1$ into $\mathcal{B}'$ and concludes that $|\mathcal{C}_1| \leq |\mathcal{B}'|$.
\end{proof}

\begin{claim} \label{clm:bound-size-C2}
    The set of clusters $\mathcal{C}_2$ found by Algorithm \ref{alg:tight-euclidean} satisfies $|\mathcal{C}_2| \leq |\mathcal{C}_1|$.
\end{claim}

\begin{proof}
    $\mathcal{S}$ is a subset of $k$-clustering and therefore $|\mathcal{S}| \leq k$. Each time we add a cluster to $\mathcal{C}_2$, we are deleting at least two clusters from $\mathcal{S}$ and adding one new cluster to $\mathcal{C}_2$. Therefore,  $|\mathcal{C}_1 \cup \mathcal{C}_2 \cup \mathcal{S}|$ decreases by at least one. Consequently, at most $|\mathcal{C}_1|$ clusters is required to be added to $\mathcal{C}_2$ before having $|\mathcal{C}_1 \cup \mathcal{C}_2 \cup \mathcal{S}| \leq k$.
\end{proof}

\begin{proof}[Proof of Theorem~\ref{thm:Euclidean-tight}] The constant factor approximation of the $\kcenter$ clustering is followed from the fact that $\Delta$ is an $O(1)$ approximation of $\kcenter$ and Claim \ref{clm:euclidean-kcenter-bound}. Now, we show Algorithm \ref{alg:tight-euclidean} terminates and achieves the desired approximation factor on $\SoR$ clustering. For a clustering $\mathcal{C}$, we denote the $\SoR$ cost of $\mathcal{C}$ by $f_{\SoRbrief}(\mathcal{C})$.

Consider the clusters in $\mathcal{S}$ after removing the clusters who are completely within $\mathcal{C}_1$. For any remaining cluster $(c, r) \in \mathcal{S}$, $c$ is covered by $\mathcal{S}'$. Assume the contrary; then, since $\mathcal{C}_{\kC} = \mathcal{B}' \cup \mathcal{S}'$ is a valid clustering, $c$ is covered by $\mathcal{B}'$. Therefore, a cluster $(p, 2\Delta)$ in $\mathcal{C}_1$ contains $c$ before expanding its radius to $3\Delta$. But then, since $r \leq \Delta$, $(p, 3\Delta)$ would have contained $(i, r)$ and $(i, r)$ would have been removed from $\mathcal{S}$ which is a contradiction.

Now, since the clusters in $\mathcal{S}'$ completely cover all the centers of the clusters in $\mathcal{S}$. By merging the clusters with respect to them, we can reduce the number of clusters in $\mathcal{S}$ to $|\mathcal{S}'|$. By Claim \ref{clm:bound-size-C1}, we know $|\mathcal{C}_1| \leq |\mathcal{B}'|$. Therefore, eventually we would have $|\mathcal{C}_1 \cup \mathcal{C}_2 \cup \mathcal{S}| \leq  |\mathcal{B}'| + |\mathcal{S}'| \leq k$ and the algorithm will terminate.

Now, we prove the guarantee on the $\SoR$ objective.

Let $(c_1, \alpha_1 \Delta), \cdots, (c_t, \alpha_t \Delta)$ be the clusters in $\mathcal{B}$ where $\alpha_i \geq 1$. From the definition of $\mathcal{B}'$ we know covering the clusters $(c_1, (\alpha_1+2) \Delta), \cdots, (c_t, (\alpha_t+2) \Delta)$ fully covers the clusters of $\mathcal{B}'$. Consider the minimum number of clusters with radius at most $\Delta$ needed to cover $\mathcal{B}'$ and call the clustering achieving it $\mathcal{N}$. A cluster with radius $\alpha \Delta$ is covered completely by $O(\alpha^d)$ clusters of radius $\Delta$, therefore, 
\begin{align*}
    |\mathcal{N}| \leq \sum_{i = 1}^{t} O((\alpha_i+2)^d) = O((\sum_{i = 1}^{t} \alpha_i)^d) 
\end{align*}
Since any the centers of any two clusters in $\mathcal{C}_1$ are at least $2\Delta$ apart, they belong to different clusters in $\mathcal{N}$ and $|\mathcal{C}_1| \leq |\mathcal{N}|$. Also, by Claim \ref{clm:bound-size-C1}, $|\mathcal{C}_1| \leq |\mathcal{B}'| \leq k$ Therefore, the $\SoR$ cost of $\mathcal{C}_1$ is at most $\min (k, O((\sum_{i = 1}^{t} \alpha_i)^d)) \cdot 3\Delta$ and comparing it with $f_{\SoRbrief}(\mathcal{C}_{\SoRbrief}) \geq \Delta \sum_{i = 1}^{t} \alpha_i$ gives the ratio $O(\min (k, (\sum_{i = 1}^{t} \alpha_i)^d) / \sum_{i = 1}^{t} \alpha_i)$. Now, we divide the rest of the analysis to two cases,

\begin{itemize}[leftmargin=*]
    \item\textbf{Case 1: $k \leq (\sum_{i = 1}^{t} \alpha_i)^d$.} 
    \begin{align*}
        \frac{\min \left(k, \left(\sum_{i = 1}^{t} \alpha_i\right)^d\right)}{\sum_{i = 1}^{t} \alpha_i} 
        = \frac{k}{\sum_{i = 1}^{t} \alpha_i} 
        \leq k /k^{\frac{1}{d}} 
        = k^{1 - \frac{1}{d}}.
    \end{align*}

    \item\textbf{Case 2: $(\sum_{i = 1}^{t} \alpha_i)^d < k$.}  
        \begin{align*}
        \frac{\min \left(k, \left(\sum_{i = 1}^{t} \alpha_i\right)^d\right)}{\sum_{i = 1}^{t} \alpha_i} 
        = (\sum_{i = 1}^{t} \alpha_i)^{d-1} 
        \leq k^{1 - \frac{1}{d}}.
    \end{align*}        
\end{itemize}
This concludes that the $\SoR$ value of $\mathcal{C}_1$ is at most a factor of $O(k^{1-\frac{1}{d}})$ away from $f_{\SoRbrief}(\mathcal{C}_{\SoRbrief})$ which itself is a constant factor away from $\opt_{\SoRbrief}$.

Similarly, the radius of any cluster in $\mathcal{C}_2$ Is at most $2\Delta$ and by Claim \ref{clm:bound-size-C2} we have $|\mathcal{C}_2| \leq |\mathcal{C}_1|$. Hence, the $\SoR$ cost of $\mathcal{C}_2$ is also at most a factor $O(k^{1-1/d})$ larger than $\opt_{\SoRbrief}$. Finally, $\mathcal{S}$ is a part of the $O(1)$-approximation $\SoR$ clustering so it's $\SoR$ cost is smaller than $O(1)\opt_{\SoRbrief}$. Putting all these three sets of clusters shows the clustering returned by Algorithm \ref{alg:tight-euclidean} is a $O(k^{1-1/d})$ larger than $\opt_{\SoRbrief}$.
\end{proof}

%% file: Sections/Appendix/prooflogk.tex
\section{Omitted Proofs of \cref{sec:log-k}} \label{app:proof-sec-logk}
In this section, we prove \cref{lem:initial} which concludes the proof of \cref{thm:greedy-final}.

\SorFacilityLP*

Following the primal-dual analysis of \citep{charikar2001clustering}, we can round an optimal solution of LP \eqref{thmt@@SorFacilityLP} to a feasible solution $\mathcal{C}$ for the bounded-radius sum-of-radii facility location problem. The solution $\mathcal{C}$ has a maximum radius of at most $3R$, a sum-of-radii cost $C$, and a facility opening cost $F$, such that $C + 3F \leq 3\cdot \opt^R_{\FL}$. Here, $\opt^R_{\FL}$ denotes the cost of an optimal solution to LP \eqref{thmt@@SorFacilityLP}. Formally,

\begin{theorem}[Adapted from Theorem 5.1 \citep{charikar2001clustering}]
    \label{thm:charikar-panigrahy-thm}
There exists an $O(n^2)$ polynomial-time algorithm that returns a solution to the radius-bounded sum-of-radii facility location problem on $(P, R, \{f_i\}_{i \in P})$ with a sum-of-radii cost $C$ and facility opening cost $F$ such that $C + 3F \leq 3\cdot \opt^R_{\FL}$, and the maximum radius of any cluster in the solution is at most $3R$. 
\end{theorem}

Now, we are ready to prove \cref{lem:initial}.

\leminitial*

\begin{proof}[Proof of \Cref{lem:initial}]
Suppose the opening costs of all centers are uniform and set to $f$, i.e., $f_i = f$ for all $i \in P$.
Then, an optimal solution to the bounded-radius sum-of-radii clustering problem on $(P, R, k)$ is a feasible solution to LP \eqref{thmt@@SorFacilityLP} with a cost of $\opt^R_{\SoRbrief} + kf$. Therefore, 
\begin{align}\label{eq:FL-to-clsuter}
    \opt^R_{FL} \leq \opt^R_{\SoRbrief} + k \cdot f.
\end{align} 
Let $\mathcal{C}_f$ denote the approximate solution to the radius-bounded facility location problem on $(P, R, f)$, as guaranteed by Theorem~\ref{thm:charikar-panigrahy-thm}. This solution satisfies $C_f + 3F_f \leq 3\cdot \opt^R_{\FL}$, where $C_f$ and $F_f$ represent the sum-of-radii and facility opening costs of $\mathcal{C}_f$, respectively.
By Eq.~\eqref{eq:FL-to-clsuter}, the sum-of-radii cost of $\mathcal{C}_f$ is at most $3\cdot (\opt^R_{\SoRbrief} + k \cdot f)$, and it opens at most $\opt^R_{\SoRbrief} / f + k$ centers (or facilities). Letting $f^* \in \left[\frac{\opt^R_{\SoRbrief}}{k}, \frac{2\opt^R_{\SoRbrief}}{k} \right]$, Theorem~\ref{thm:charikar-panigrahy-thm} implies a solution $\mathcal{C}_{f^*}$ for the radius-bounded sum-of-radii facility location problem on $(P, R, f^*)$ that opens at most $2k$ centers and has sum-of-radii cost of at most $9\cdot \opt^R_{\SoRbrief}$.

\medskip
However, it remains to show how we can find a ``good'' estimate of $\opt^R_{\SoRbrief}$. It can be done via a binary search. By definition, any $k$-clustering, including the one minimizing the bounded radius sum-of-radii cost for radius bound $R$ must a maximum radius of at least $\opt_{\kcenter}$, therefore, $\opt_{\kcenter} \leq \opt^R_{\SoRbrief}$. Similarly, a $k$-clustering achieving $k$-center objective $\opt_{\kcenter}$ has sum-of-radii objective at most $k \opt_{\kcenter}$. Run the standard farthest-first $k$-center algorithm of \citet{gonzalez1985clustering} and let $D$ be the largest cluster radius returned by this algorithm. Let $d_{\min} = \frac{D}{2}$ and $d_{\max} = k D$. Since this algorithm is a $2$-approximation algorithm for the $k$-center problem, 
\begin{align*}
    d_{\min} \leq \opt_{\kcenter} \leq \opt^R_{\SoRbrief} \leq k\opt_{\kcenter} \leq d_{\max}
\end{align*}

First, we set $f = d_{\text{min}} / k$.
In each iteration, by the guarantee of Theorem~\ref{thm:charikar-panigrahy-thm}, we solve the radius-bounded sum-of-radii facility location on $(P, R, f)$ to obtain a (clustering) solution $\mathcal{C}_f$ such that 
\begin{align*}
    F_f = |\mathcal{C}_f| \times f 
    \overset{\text{Theorem~\ref{thm:charikar-panigrahy-thm}}}{\le} \opt_{\FL}^R  
    \overset{\text{Eq.~\eqref{eq:FL-to-clsuter}}}{\le} \opt_{\SoRbrief}^R + k f.
\end{align*} 
Hence, If $|\mathcal{C}_f| > 2k$, then $f < \opt^R_{\SoRbrief} / k$ and for the next round, we increase the estimate $f$ by a factor of $2$. We continue this process until for $f = \bar{f}$,  $|\mathcal{C}_{\bar{f}}| \leq 2k$. Since $\bar{f}$ is the smallest estimate with such property in our search, it holds that $\bar{f} < 2\opt^R_{\SoRbrief} / k$. 
Hence, by Theorem~\ref{thm:charikar-panigrahy-thm}, we can find a solution $\mathcal{C}_{\bar{f}}$ for the radius-bounded sum-of-radii facility location problem on $(P, R, \bar f)$ that opens $|\mathcal{C}_{\bar{f}}| \le 2k$ centers and has sum-of-radii cost of at most 
\begin{align*}
    3\cdot \opt_{\FL}^R 
    \overset{\text{Eq.~\eqref{eq:FL-to-clsuter}}}{\le} 3\cdot (\opt_{\SoRbrief}^R + k \cdot \bar{f}) 
    \le 9\cdot \opt^R_{\SoRbrief}.
\end{align*}

The termination of the algorithm follows from the fact that $d_{\text{max}} \geq \opt^R_{\SoRbrief} \geq d_{\text{min}}$. After at most $\log \frac{d_{\max}}{d_{\min}} = O(\log k)$ iterations, the doubling search method will find a good estimate $\bar{f}$, as described. Hence, the total runtime is $\log k$ times the runtime of the algorithm from Theorem~\ref{thm:charikar-panigrahy-thm}, which is $O(n^2 \log k)$.
\end{proof}

%% file: Sections/Appendix/HigherNormSoR.tex
\section{Adapting the Algorithms for Bounded Radius $\ell_p$-norm-of-Radii Clustering}
\label{app:pnorm}

In this section we will consider the problem of minimizing any $\ell_p$ norm of cluster radii given a bound $R$ on the cluster radii. 

\begin{definition}[Bounded Radius Sum-of-$\text{Radii}^p$ Clustering]
\label{def:bounded-ellp}
Given a metric space $X = (P,d)$, a radius bound parameter $R \geq \opt_{\kcenter}$, and a fixed constant $p \geq 1$, the goal is to output a clustering $\mathcal{C} \coloneqq (C_1, \dots, C_k)$ with respective radii $r_1, \cdots, r_k$ that minimizes $ (\sum_{i} r_i^p)^\frac{1}{p}$, constrained to $\max_{i} r_i \leq R$.  
\end{definition}
 
\subsection{$(O(1), O(\log n))$-Bicriteria Approximation Algorithm}
Let $\opt^R_{\PoRbrief}$ denote the cost of the optimal  $\PoR$ clustering with bounded radius $R$, as defined in Definition~\ref{def:bounded-ellp}. In this section, we will extend the bicriteria approximation for the bounded radius sum-of-radii clustering to this problem.

\begin{theorem}\label{thm:greedy-log-ellp}
For each fixed $p \geq 1$, given a feasible clustering $\mathcal{C}_0$ with a maximum radius of $R_0$, a $\PoR$ cost $\Gamma_0$, $|\mathcal{C}_0| > k$ clusters, and a parameter $0 < \eps \leq 1$, there exists an algorithm with runtime $O(|\mathcal{C}_0|^2 n)$ that transforms $\mathcal{C}_0$ into a $k$-clustering $\mathcal{C}$. The resulting clustering $\mathcal{C}$ has a maximum radius of at most $\max(R_0, \eps R) + 2R$ and a $\PoR$ cost of at most $O\left( \frac{1}{\eps} \left(\Gamma_0^p + \log(|\mathcal{C}_0| - k) \cdot (\opt^R_{\PoRbrief})^{p} \right)^\frac{1}{p}\right)$.
\end{theorem}

The new greedy algorithm closely follows the approach of \cref{alg:warmup,alg:linear}. However, instead of solving the optimization problem $\argmin_{i,r} \frac{r}{n_i(r)}$ in Line \ref{ln:greedy-choice}, it solves $\argmin_{i,r} \frac{r^p}{n_i(r)}$.

It is worth noting that by setting $R = \infty$, the algorithm effectively solves the unbounded version. As a result, our algorithm also applies to minimizing the $\ell_p$ norm of cluster radii without constraints.

\begin{algorithm}
\caption{Pseudo-code for Our Algorithm}\label{alg:logarithmic-ellp}
\begin{algorithmic}[1]
\Procedure{$\ell_p$ Norm Greedy Cluster Discovery}{$R, k, \mathcal{C}_0, R_0, \eps$}
    \State {\bf initialize} $\mathcal{F} = \emptyset, \mathcal{C} = \mathcal{C}_0, R' = \max(\eps R, R_0)$
    \While{$|\mathcal{C}| + |\mathcal{F} | > k$}
        \State $P' = \text{centers of the clusters in } \mathcal{C}$.
        \State{$(i^*, r_i^*) \leftarrow \argmin_{i,r}  \frac{r^p}{n_i(r)}$} \Comment{$\forall i \in P'$ and $r \leq 2R$, where $n_i(r) \ge 1$} \label{ln:greedy-choice-ellp}
        \State \Comment{$S_i(r) = \{c\in \mathcal{C} \;|\; d(c,i) \le r\}$}
        \State \Comment{$n_i(r) = \min (|S_i(r)|-1, |\mathcal{C}| + |\mathcal{F}| - k)$}
        \State $T_{i^*} \leftarrow \bigcup_{j\in S_{i^*}(r_i^*)}C_j$, and $R^*_i\leftarrow \max_{v\in T_{i^*}}d(i^*, v)$
        \State $\mathcal{C} \leftarrow \mathcal{C} \setminus S_{i^*}(r_i^*)$
        \If{$R_i^* > R'$}
            \State $\mathcal{F} \leftarrow \mathcal{F} \cup \{F_{i^*} := (i^*, R' + 2R)\}$
            \State {\bf remove} any cluster that is completely included in $F_{i^*}$\label{ln:trim-ellp}
        \Else
            \State $\mathcal{C} \leftarrow \mathcal{C} \cup \{C_{i^*} := (i^*, R_i^*)\}$
        \EndIf
    \EndWhile
    \State \Return clusters in $\mathcal{C} \cup \mathcal{F}$
\EndProcedure
\end{algorithmic}
\end{algorithm}

\medskip

The proof of Theorem \ref{thm:greedy-log-ellp} is closely related to the proof of Theorem \ref{thm:greedy-log-generalized}. Therefore, we present only the details of the different parts.

\begin{claim}\
    The radius of any cluster in $\mathcal{C}^t$ is at most $R'$.
\end{claim}

\begin{claim}
    The cluster centers of $\mathcal{F}^{t+1} \cup \mathcal{C}^{t+1}$ is a subset of the cluster centers of $\mathcal{F}^t \cup \mathcal{C}^t$.
\end{claim}

\begin{claim}
    Consider an iteration $t$ of the greedy algorithm. For every pair of centers $f \in \mathcal{F}^t$ and $c \in \mathcal{C}^t$, $d(f, c) > 2R$.  
\end{claim}

\begin{claim}
    Consider an iteration $t$ of the greedy algorithm. For every pair of centers $f_1, f_2$ in $\mathcal{F}^t$, $d(f_1, f_2) > 2R$.
\end{claim}

\begin{claim}
    Consider an iteration $t$ of the greedy algorithm, $|\mathcal{F}^t| \leq k$ and thus, the greedy algorithm terminates with at most $k$ clusters.
\end{claim}

\begin{lemma}
    Consider an iteration $t$ of Algorithm~\ref{alg:logarithmic-ellp} and let $i^*$ and $r^*$ be respectively the point and radius minimizing the ratio $\frac{r^p}{n_{i}(r)}$ with $r \leq 2R$ in this iteration. Then, $\frac{(r^*)^p}{n_{i^*}(r^*)} \leq {(\opt^R_{\PoRbrief})^p}/(|\mathcal{F}^t| + |\mathcal{C}^t| - k)$.
\end{lemma}

The following statement is the key lemma that helps us bound the increase in the objective function after each iteration of Algorithm \ref{alg:logarithmic-ellp}.  We will utilize the {\em generalized approximate triangle inequality}. 

\begin{lemma}[Lemma A.1 in~\citep{makarychev2019performance}]
    \label{lem:approx-triangle}
    Let $x$ and $y_1, \cdots, y_n$ be non-negative real numbers and $\lambda > 0, p \geq 1$. Then,
    \begin{equation*}
        (x + \sum\limits_{i = 1}^n y_i)^p \leq (1+\lambda)^{p-1} x^p + (\frac{(1+\lambda)n}{\lambda})^{p-1} \sum\limits_{i = 1}^n y_i^p
    \end{equation*}
\end{lemma}

\begin{lemma}\label{lem:increase-cost-ellp}
    Let $(i^*,r^*_{i})$ be the minimizer of  Line~\ref{ln:greedy-choice-ellp} in iteration $i$ of Algorithm~\ref{alg:logarithmic-ellp}.
    The $\PoR$ cost to the power $p$ of $\mathcal{G}^i \cup \mathcal{C}^i$ is increased by $O(1) \cdot {r^*_{i}}^p$. 
\end{lemma}

\begin{proof}
Let $l = \max_{(c,r) \in S_{i^*}(r^*_i)} r$. Then, $R_i^* \leq r^*_i + l$. Where $R_i^*$ is the radius of the newly constructed cluster. Now, one of the following cases may happen,

\begin{itemize}[leftmargin=*]
        \item\textbf{Case 1: $l \leq 2^{p+2} r$.} We bound on the increase in the objective to the power $p$.
        \begin{align*}
           &{R_i^*}^p - l^p \leq (l + r)^p - l^p \leq (l + r)^p \leq ((2^{p+2} + 1))^p r^p
        \end{align*}
        
         \item\textbf{Case 2: $l > 2^{p+2} r$} 
         
         Let $C = (c, l)$ be the cluster in $S_{i^*}(r^*_i)$ with radius $l$. Since $(i^*,r^*_{i})$ was the minimizer of  Line~\ref{ln:greedy-choice-ellp}, $|S_{i^*}(r^*_i)| \geq 2$. Let $C' = (c', l')$ be a cluster other than $C$ in $S_{i^*}(r^*_i)$. Since no cluster is located completely inside another cluster, $C'$ should have a radius larger than $l - 2r^*_{i}$, else for each $q \in C'$ we have, 
         \begin{align*}
           &d(q, c) \leq d(q, c') + d(c', i^*) + d(i^*, c) \leq l - 2r^*_{i} + r^*_{i} + r^*_{i} = l
        \end{align*}
        And $C'$ would be completely included in $C$.

        Now after this iteration, we will add a cluster with radius at most $l + r^*_i$ to $\mathcal{G}^i \cup \mathcal{C}^i$ and delete two clusters with radii at least $l$ and $l - 2r^*_i$. Now, We will apply the Lemma \ref{lem:approx-triangle} to bound the increase in the objective function.
        
        Set $\lambda \leq \frac{1}{3p}, x = l, y = r$. We know that $(1 + \frac{1}{3p})^{p-1} \leq \sqrt[3]{e} \leq 1.4$,
        \begin{equation*}
            (l+r)^p \leq 1.4 \cdot l^p + (3p+1)^{p-1} r^p
        \end{equation*}
        Now, we bound the increase in the objective function,
        \begin{align*}
            (l+r)^p -  l^p - (l - 2r)^p &\leq 1.4 \cdot l^p + (3p+1)^{p-1} r^p -  l^p - (l - 2r)^p \\ 
            &\leq (3p+1)^{p-1} r^p - 0.1 \cdot l^p \\
            &\leq (3p+1)^{p-1} r^p
        \end{align*}
        So, the increase in the objective function in each iteration is bounded by $((2^{p+2} + 1))^p r^p$.
        
    \end{itemize}
\end{proof}

\begin{lemma}
    Let $(i^*,r^*_{i})$ be the minimizer of  Line~\ref{ln:greedy-choice-ellp} in iteration $i$ of Algorithm~\ref{alg:logarithmic-ellp}. 
    The $\text{sum-of-radii}^p$ cost of the constructed clustering after $m$ iterations to the power $p$ is at most $ 
O(\frac{1}{\eps^p}) (C_0^p + \sum_{i = 1}^{m} (r^*_{i})^p)$.
\end{lemma}

This concludes the proof of Theorem \ref{thm:greedy-log-ellp}, which in turn proves Theorem \ref{thm:greedy-linear-higher-norms}.

%% file: Sections/Appendix/LPbased.tex
\section{Adapting the LP-Based Approach for SoR to BRSoR}
\label{app:lp-based}
In this section, we adapt the LP-based framework of \citet{charikar2001clustering} to the BRSoR clustering problem.The resulting algorithm achieves an $O(1)$-approximation for the SoR objective while violating the prescribed cluster-radius bound by at most a constant factor. For a detailed description of the LP-based algorithm for SoR clustering, see Section~5 of \citet{charikar2001clustering}.
\begin{theorem}
\label{thm:lp}
    Given an upper bound $R$ on the maximum cluster radius, for any $0 < \epsilon \leq 9$, there exists an algorithm that runs in time $O(n^{3 + \frac{18}{\eps}} \log n)$ and outputs a clustering $\mathcal{C} = \{C_1, \dots, C_k\}$ with respective radii $\{r_1, \dots, r_k\}$ such that $\sum_{i=1}^k r_i \leq (3.504 + \eps) \cdot \opt^R_{\SoRbrief}$, and $\max_{i \in [k]} r_i \leq 5R$.
\end{theorem}


\paragraph{Description of the algorithm.} 
First, the algorithm guesses the $\ell$ largest clusters of the optimal bounded radius clustering. This step alone, blows up the overall runtime of the algorithm by a factor of $O(n^{2\ell})$, as there are $O(n^2)$ possible candidate clusters. 
Let $R \geq r_1 \geq \cdots \geq r_{\ell}$ represent these guesses. Assuming that they are correct, it can be shown that $r_\ell \leq {\opt^R_{\SoRbrief}}/{\ell}$. 

\begin{theorem}[Adapted from~\cite{charikar2001clustering}]
\label{thm:adapt-charikar}
There exists a $O(n^3\log n)$ algorithm that constructs a solution of bounded-radius sum-of-radii $k$-clustering with radius bound $R$ with cost at most $3.504 \cdot \opt^R_{\SoRbrief} + 9\cdot R$.
\end{theorem}

Here we provide a proof sketch of Theorem~\ref{thm:lp}. First, we guess the $\ell$ largest clusters $C_1, \cdots, C_{\ell}$ of the optimal solution with respective radii $r_1 \ge \cdots \ge r_{\ell}$. Let $P' = P \setminus \bigcup_{i\in [\ell]} C_i$, the set of points in $P$ not covered by any of $C_1, \cdots, C_\ell$. Moreover, let $k' = k-\ell$. Then, we apply Theorem~\ref{thm:adapt-charikar} on $P'$ (while allowing all of $P$ to be centers of the clusters) with cluster parameter $k-\ell$ and radius bound $R' = r_\ell$. Hence, it outputs a clustering $C'_1,\cdots, C'_{k-\ell}$ of $P'$ with sum-of-radii cost at most $3.504 \cdot \opt_{\SoRbrief}^{R'} + 9R'$. In particular, when $C_1, \cdots, C_\ell$ are the $\ell$ largest clusters in an optimal solution of the original instance, $\opt^{R'}_{\SoRbrief} \le \opt^R_{\SoRbrief} - \sum_{i=1}^\ell r_i$. Moreover, in this case, it holds that $r_\ell \le \opt^R_{\SoRbrief} / \ell$. Hence the sum-of-radii cost of $C'_1, \cdots, C'_{k-\ell}$ is at most $3.504\cdot (\opt^R_{\SoRbrief} - \sum_{i=1}^\ell r_i) + \frac{9}{\ell}\cdot \opt^R_{\SoRbrief}$. Hence, by setting $\ell = 9/\eps$, the clustering $C_1, \cdots, C_\ell, C'_1, \cdots, C'_{k-\ell}$ has sum-of-radii cost at most $3.504\cdot (\opt^R_{\SoRbrief} - \sum_{i=1}^\ell r_i) + \frac{9}{\ell}\cdot \opt^R_{\SoRbrief} + \sum_{i=1}^\ell r_i \le (3.504+\eps)\cdot \opt^R_{\SoRbrief}$.
Moreover, since there are $O(n^{2\ell})$ possible choices for guessing $C_1, \dots, C_\ell$, the total runtime of the algorithm is $O(n^{2\ell})$ times the runtime of the algorithm from Theorem~\ref{thm:adapt-charikar}, which is $O(n^{3 + 18/\eps} \log n)$.
To complete the proof of Theorem~\ref{thm:lp}, it only remains to show that none of $C'_1, \cdots C'_{k-\ell}$ has radius larger than $5R$. First, we need to describe the approach of \citet{charikar2001clustering} in Theorem \ref{thm:adapt-charikar}.

Their approach involves finding a solution by solving carefully selected instances of the sum-of-radii facility location problem. They begin with two fixed cluster opening costs, $f_1$ and $f_2$, and compute approximate solutions using the rounding algorithm from Theorem~\ref{thm:charikar-panigrahy-thm} for  LP \ref{thmt@@SorFacilityLP}, incorporating the threshold $r_{\ell}$ on the radii. Notably, their algorithm for sum-of-radii clustering relies on solving the relaxation LP \ref{thmt@@SorFacilityLP}.

\SorFacilityLP*

Initially, $f_1$ is set to a sufficiently large value and $f_2$ to a sufficiently small value such that the returned solutions, $\mathcal{C}_1$ and $\mathcal{C}_2$ respectively contain fewer and more than $k'$ clusters, respectively. A binary search is then performed until $f_1 - f_2 \leq \frac{\opt_{\SoRbrief}}{2^n \ell n}$. The update rule in the binary search is as follows: compute the solution for $f' = \frac{f_1 + f_2}{2}$. If the solution opens fewer than $k$ clusters, set $f_1 = f'$; otherwise, set $f_2 = f'$.

Once $f_1$ and $f_2$ are sufficiently close, they combine the solutions of these two clusterings into a $k$-clustering. First, any cluster in $\mathcal{C}_2$ that is disjoint from clusters in $\mathcal{C}_1$ is added to $\mathcal{C}_1$. This ensures that every cluster in $\mathcal{C}_2$ intersects with at least one cluster in $\mathcal{C}_1$. Next, the clusters are grouped into different groups, where each group consists of a cluster from $\mathcal{C}_1$ and a subset of clusters from $\mathcal{C}_2$ that intersect with it. If a cluster in $\mathcal{C}_2$ intersects with multiple clusters in $\mathcal{C}_1$, it is arbitrarily grouped with one of them.

For a group $\mathcal{G}$, let $\mathcal{C}(\mathcal{G})$ denote the cluster in $\mathcal{C}_1$, and let $\mathcal{F}(\mathcal{G})$ represent all the clusters in $\mathcal{C}_2$ that belong to $\mathcal{G}$.
For each group $\mathcal{G}$, the algorithm either selects the cluster $\mathcal{C}(\mathcal{G})$ and expands it to cover all clusters in $\mathcal{F}(\mathcal{G})$, increasing its radius by at most a factor of $3$, or it selects every cluster in $\mathcal{F}(\mathcal{G})$ and expands their radii by a factor of $3$.

Now, we are ready to bound the radii in Theorem \ref{thm:lp}.

\begin{proof}[Proof of the radius bound in Theorem \ref{thm:lp}]
    Consider the first method for handling clusters in a group $\mathcal{G}$. The cluster $\mathcal{C}(\mathcal{G})$ has a radius of at most $R$. The clusters in $\mathcal{F}(\mathcal{G})$ also have radii bounded by $R$ and intersect with $\mathcal{C}(\mathcal{G})$, so the maximum distance between their centers and the center of $\mathcal{C}(\mathcal{G})$ is at most $2R$. Expanding the radius of $C(\mathcal{G})$ to $5R$ ensures that it covers all clusters in $\mathcal{F}(\mathcal{G})$ when their radii are tripled.

Additionally, in the second method of handling clusters in a group $\mathcal{G}$, since the radii of all clusters in $\mathcal{F}(\mathcal{G})$ are bounded by $R$, no added cluster will have a radius larger than $3R$.

\end{proof}